\documentclass[aps,prx,reprint,amsmath,amssymb,longbibliography,noeprint,floatfix]{revtex4-2}
\usepackage{mathtools,amsthm}
\usepackage{booktabs,microtype,xcolor,graphicx}
\definecolor{ray}{RGB}{0,87,104}
\definecolor{partner}{RGB}{155,66,22}
\newcommand{\figstroke}[2]{%
  \put(0,0){\color{#1}\pdfliteral{q 1 J 1 j #2 Q}}}
\newcommand{\figdot}[3]{%
  \put(#1,#2){\pdfliteral{q 1 J #3 w 0 0 m 0 0 l S Q}}}
\newcommand{\figlabel}[3]{\put(#1,#2){\makebox(0,0){#3}}}
\newcommand{\figarrow}[4]{%
  \put(#1,#2){\color{#4}\rotatebox{#3}{%
    \pdfliteral{q 3.5 0 m -3 -2.1 l -2 0 l -3 2.1 l h f Q}}}}
\newcommand{\site}[3]{%
  \figdot{#1}{#2}{13.8}{\color{white}\figdot{#1}{#2}{12.3}}%
  \figlabel{#1}{#2}{\sffamily\bfseries\footnotesize #3}}
\newcommand{\cloudpoints}{%
  \color{black!20}%
  \figdot{26}{52}{4}\figdot{37}{94}{4}%
  \figdot{64}{17}{4}\figdot{92}{98}{4}%
  \figdot{147}{16}{4}\figdot{151}{64}{4}%
  \figdot{175}{88}{4}\figdot{69}{55}{4}%
  \figdot{119}{73}{4}\figdot{188}{16}{4}}
\newcommand{\foursites}{%
  \site{53}{74}{1}\site{135}{95}{2}\site{88}{14}{3}\site{174}{40}{4}}

\newcommand{\pairrows}[4]{%
  \figstroke{ray}{1.1 w 0 50 m 122 50 l S}%
  \figstroke{partner}{1.1 w 0 0 m 122 0 l S}%
  \multiput(27,50)(34,0){3}{\figarrow{0}{0}{0}{ray}}%
  \multiput(27,0)(34,0){3}{\figarrow{0}{0}{0}{partner}}%
  \site{10}{50}{1}\site{44}{50}{2}\site{78}{50}{3}\site{112}{50}{4}%
  \site{10}{0}{#1}\site{44}{0}{#2}\site{78}{0}{#3}\site{112}{0}{#4}}
\newcommand{\ladderdiagram}{%
  \figstroke{black!75}{0.85 w [2.4 2.4] 0 d
      10 50 m 10 0 l 44 50 m 44 0 l 78 50 m 78 0 l 112 50 m 112 0 l S}%
  \pairrows{1}{2}{3}{4}}
\newcommand{\crosseddiagram}{%
  \figstroke{black!75}{0.85 w [2.4 2.4] 0 d
      10 50 m 55 33 89 17 112 0 c 112 50 m 89 33 55 17 10 0 c
      44 50 m 43 33 54 17 78 0 c 78 50 m 54 33 43 17 44 0 c S}%
  \pairrows{4}{3}{2}{1}}
\newcommand{\turndiagram}{%
  \figstroke{black!75}{0.85 w [2.4 2.4] 0 d
      10 50 m 10 0 l 44 50 m 78 0 l 78 50 m 44 0 l 112 50 m 112 0 l S}%
  \pairrows{1}{3}{2}{4}}

\newcommand{\phaseplate}[1]{%
  \figstroke{ray!12}{-5 -18 m 4 -21 l 4 17 l -5 20 l h f}%
  \figstroke{ray!55}{4 -21 m 7 -19 l 7 19 l 4 17 l h f}%
  \figstroke{ray}{0.9 w -5 -18 m 4 -21 l 4 17 l -5 20 l h S
    -5 20 m -2 22 l 7 19 l 7 -19 l 4 -21 l S 4 17 m 7 19 l S
    0.55 w -5 -12 m 4 -15 l -5 -6 m 4 -9 l -5 0 m 4 -3 l
    -5 6 m 4 3 l -5 12 m 4 9 l S}%
  \ifnum#1=0
    \figstroke{ray}{0.9 w 17 -11 m 17 11 l 26 -11 m 26 11 l
                    35 -11 m 35 11 l 44 -11 m 44 11 l S}%
  \else
    \figstroke{ray}{0.9 w 20 -11 m 14 11 l 29 -11 m 23 11 l
                    38 -11 m 32 11 l 47 -11 m 41 11 l S}%
  \fi}

\usepackage[bookmarksnumbered,hidelinks]{hyperref}
\hypersetup{
  pdftitle={One Maxwell Field, Two Resolutions: A Unified Kinetic Limit for Polarized Radiative Transfer and Coherent Backscattering},
  pdfauthor={Zihua Wu}}
\newtheorem{theorem}{Theorem}
\newtheorem{corollary}[theorem]{Corollary}
\newtheorem{proposition}[theorem]{Proposition}
\newcommand{\papertitle}{One Maxwell Field, Two Resolutions}
\newcommand{\papersubtitle}{A Unified Kinetic Limit for Polarized Radiative Transfer and Coherent Backscattering}
\newcommand{\tablespacing}{\renewcommand{\arraystretch}{1.15}}
\newcommand{\referencefile}{\IfFileExists{./references.bib}%
  {\bibliography{references}}{\bibliography{../references}}}
\newcommand{\R}{\mathbb R}
\newcommand{\C}{\mathbb C}
\newcommand{\E}{\mathbb E}
\newcommand{\Prob}{\mathbb P}
\newcommand{\N}{\mathbb N}
\newcommand{\ii}{\mathrm i}
\newcommand{\dd}{\,\mathrm d}
\newcommand{\eps}{\varepsilon}
\newcommand{\freq}{\mathfrak{z}}

\newcommand{\HH}{\mathcal H}
\newcommand{\SO}{\mathrm{SO}(3)}
\newcommand{\av}[1]{\left\langle #1\right\rangle}
\newcommand{\phys}{\mathbf U}
\newcommand{\marklaw}{\mathfrak m}
\newcommand{\SpecPower}{\mathsf P}
\newcommand{\CalWindow}{\Lambda}
\newcommand{\cutindex}{j_*}
\newcommand{\Sph}{\mathbb S^2}

\newcommand{\Weyl}{\mathcal W}
\newcommand{\Cone}{\mathcal B}
\newcommand{\LaD}{\mathcal B_{\mathrm L}}
\newcommand{\Rev}{\mathcal B_{\mathrm C}}
\newcommand{\Lorder}[1]{\mathcal B_{\mathrm L,#1}}
\newcommand{\Corder}[1]{\mathcal B_{\mathrm C,#1}}
\newcommand{\qdir}{\hat{\mathbf q}}
\newcommand{\StI}{\mathbf I}
\newcommand{\StJ}{\mathbf J}
\newcommand{\StK}{\mathbf K}
\newcommand{\StZ}{\mathbf Z}
\newcommand{\Scat}{\mathbf S}
\newcommand{\Kamp}{K^{\rm amp}_\kappa}
\DeclareMathOperator{\St}{St}
\newcommand{\TT}{\mathsf T}
\newcommand{\1}{\mathbf 1}
\newcommand{\trans}{\mathsf T}
\newcommand{\kv}{k_{\mathrm{in}}}
\newcommand{\om}{\hat{\mathbf s}}
\newcommand{\mat}[1]{\C^{#1\times #1}}

\DeclareMathOperator{\tr}{tr}

\DeclareMathOperator{\diag}{diag}

\allowdisplaybreaks[1]

\begin{document}
\title{\papertitle:\texorpdfstring{\\}{ }\papersubtitle}
\author{Zihua Wu}
\email{wuzihua@pku.edu.cn}
\noaffiliation
\begin{abstract}
Two pulses can have identical limiting Stokes radiance and energy
flux throughout their evolution yet give different mean intensities
near exact backscattering. We derive this distinction from Maxwell's
equations in a Poisson cloud of independently oriented particles,
allowing overlap and zero absorption. As wavelength and particle
size decrease together, the number density increases to maintain
any prescribed finite optical depth. At fixed macroscopic resolution,
the ladder pairing of paths with equal visit orders yields the
diffuse part of vector radiative transfer. A spatially integrated
measurement that resolves the narrowing backward cone in momentum
space also retains interference between reciprocal paths. Both
laws follow order by order from one orthogonal expansion of the
field, with the sum of absolute errors vanishing uniformly on every
finite time interval starting at zero. An incident phase gradient
translates the limiting cone profile. After the short-wave limit,
increasing a transverse gradient leaves only the ladder background
in a fixed window, so subtraction isolates the interference.
A growing longitudinal component moves both contributions out
of view. For each fixed gradient, a window following the shift
recovers the original limiting mean.
\end{abstract}

\maketitle
\section{Introduction}\label{sec:introduction}

The vector radiative transfer equation (VRTE) predicts how
light redistributes its intensity and polarization as it
propagates through a scattering medium. Once the medium and
the initial Stokes radiance are specified, the equation
determines the radiance at every later time. Even this entire
history can leave an observable property of the light undetermined.

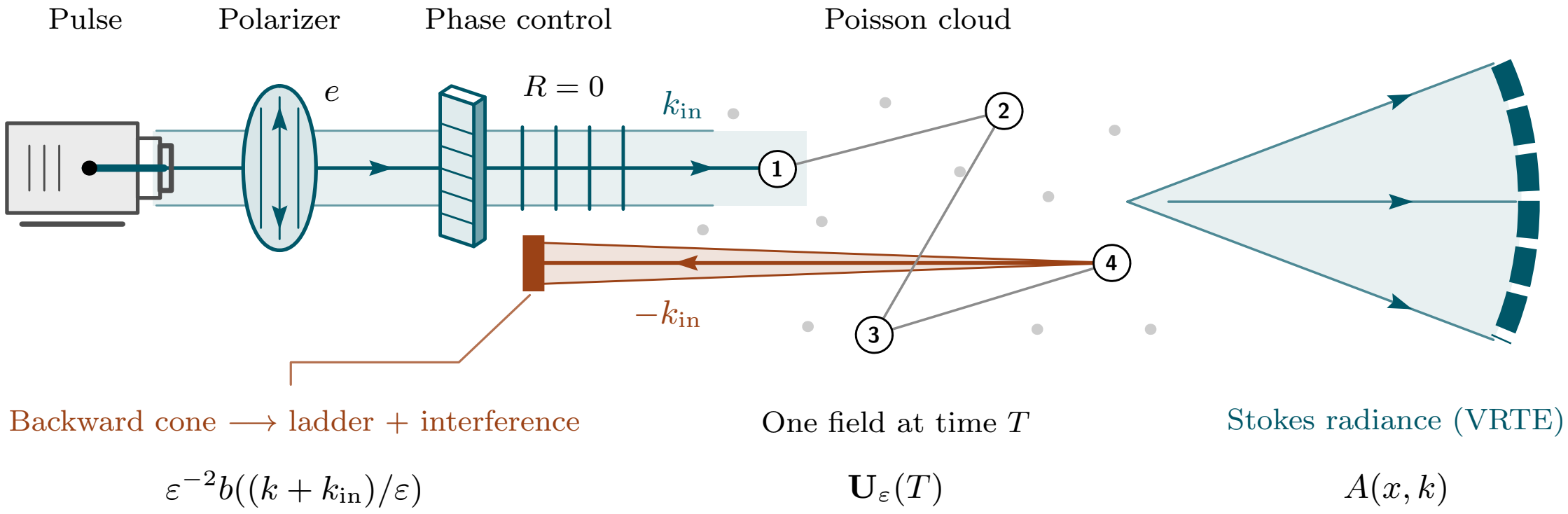
\begin{figure*}[!htb]
\centering
\setlength{\unitlength}{1bp}
\begin{picture}(432,144)
\small
\figlabel{24}{135}{\footnotesize Pulse}
\figlabel{76}{135}{\footnotesize Polarizer}
\figlabel{140}{135}{\footnotesize Phase control}
\figlabel{247}{135}{\footnotesize Poisson cloud}
\figstroke{ray!9}{42 85 m 217 85 l 217 105 l 42 105 l h f}
\figstroke{ray!60}{0.55 w 43 85 m 192 85 l 43 105 m 192 105 l S}
\figstroke{ray}{1 w 44 95 m 205 95 l S}
\figarrow{103}{95}{0}{ray}\figarrow{189}{95}{0}{ray}
\figstroke{black!8}{3 83 35 24 re f}
\figstroke{black!70}{1 w 3 83 35 24 re S 38 87 6 16 re S
    1.4 w 44 89 3 12 re S 7 80 m 34 80 l S
    0.55 w 9 89 m 9 101 l 13 89 m 13 101 l 17 89 m 17 101 l S}
\figstroke{ray}{2 w 24 95 m 45 95 l S}
\figdot{25}{95}{4}
\figstroke{ray!15}{76 117 m 89 117 89 73 76 73 c 63 73 63 117 76 117 c f}
\figstroke{ray}{1 w 76 117 m 89 117 89 73 76 73 c 63 73 63 117 76 117 c S
  .55 w 71 79 m 71 111 l 81 79 m 81 111 l 76 76 m 76 114 l S}
\figarrow{76}{108}{90}{ray}\figarrow{76}{82}{-90}{ray}
\figlabel{90}{115}{$e$}
\put(124,95){\begin{picture}(0,0)\phaseplate{0}\end{picture}}
\figlabel{152}{117}{\footnotesize $R=0$}
\figlabel{184}{112}{\color{ray}$\kv$}
\figstroke{ray!9}{303 86 m 401 123 l 411 101 411 71 401 49 c h f}
\figstroke{ray!70}{0.65 w 303 86 m 401 123 l 303 86 m 401 49 l
    314 86 m 407 86 l S}
\figarrow{376}{113.55}{20.69}{ray}\figarrow{376}{86}{0}{ray}
\figarrow{376}{58.45}{-20.69}{ray}
\figstroke{ray}{5.8 w 0 J [10 2.6] 0 d 403 123 m 413 101 413 71 403 49 c S}
\figstroke{partner!15}{146 64 m 299 69.6 l 146 75 l h f}
\figstroke{partner}{0.55 w 146 64 m 299 69.6 l 146 75 l S
    1 w 297 69.6 m 146 69.6 l S}
\figarrow{185}{69.6}{180}{partner}
\figlabel{180}{56}{\color{partner}$-\kv$}
\figstroke{partner}{5.8 w 0 J 144 62 m 144 77 l S}
\figstroke{partner!75}{0.6 w 143 61 m 124 43 l 79 43 l 79 37 l S}
\put(170,40){\scalebox{.74}{\begin{picture}(196,108)
  {\cloudpoints}
  \figstroke{black!45}{0.9 w 53 74 m 135 95 l 88 14 l 174 40 l S}
  \foursites
\end{picture}}}
\figlabel{80}{27}{\color{partner}\footnotesize Backward cone $\longrightarrow$ ladder + interference}
\figlabel{80}{9}{$\eps^{-2}b((k+\kv)/\eps)$}
\figlabel{241}{27}{\footnotesize One field at time $T$}
\figlabel{241}{9}{$\phys_\eps(T)$}
\figlabel{375}{27}{\color{ray}\footnotesize Stokes radiance (VRTE)}
\figlabel{375}{9}{$A(x,k)$}
\end{picture}
\caption{One pulse, two observations. The phase control prepares
the reference pulse ($R=0$) or a pulse with a transverse
phase gradient $Rh$ at $t=0$. For either preparation both
detectors sample the same field at time $T$.
The radiance measurement has fixed spatial and angular resolution.
The backward window resolves the offset from $-\kv$ and integrates
over position. The four particles shown belong to a cloud filling
all of space.}\label{fig:apparatus}
\end{figure*}

Consider two preparations of a collimated pulse
(Fig.~\ref{fig:apparatus}). Impose a transverse phase gradient
on the second pulse and keep the gradient fixed as the wavelength
decreases. The wavefront tilt tends to zero, and the two pulses
have the same limiting radiance. The peak of coherent
backscattering (CBS), however, narrows on the very scale of
the tilt. A detector that resolves the peak can register a
shift by a finite fraction of its width.

The source of diffuse radiation in the VRTE explains why
the tilt becomes invisible to transport. Write $\StI_{\rm c}$ for the
Stokes column of the direct beam traveling along $\om$ and
$\StI_{\rm d}(\qdir)$ for the diffuse radiance in direction
$\qdir$. With the background speed set to one, the latter obeys
\begin{equation}\label{eq:classical-vrte}
 \begin{aligned}
 (\partial_t+\qdir\cdot\nabla_{\mathbf r})\StI_{\rm d}(\qdir)
   ={}&-n_0\StK(\qdir)\StI_{\rm d}(\qdir)
       +n_0\StZ(\qdir,\om)\StI_{\rm c}\\
     &+n_0\int_{\Sph}\StZ(\qdir,\qdir')\StI_{\rm d}(\qdir')\,\dd\Omega' .
 \end{aligned}
\end{equation}

Here $\StI=(I,Q,U,V)^\trans$ is a Stokes column, $n_0$ is the
number density, and $\StK$ and $\StZ$ are the orientation-averaged
extinction and phase matrices at the carrier frequency.
Setting $\partial_t\StI_{\rm d}=0$ gives the diffuse equation
of Refs.~\cite[Eq.~(8.10.6)]{MishchenkoTravisLacis2006}
and \cite[Eq.~(15)]{wu2023firstprinciples}.

At each point a common phase on the two transverse electric
components cancels from all four Stokes parameters and hence
from the source $n_0\StZ\StI_{\rm c}$. Two waves
that enter a scattering path at opposite ends sample the
incident phase at different points.

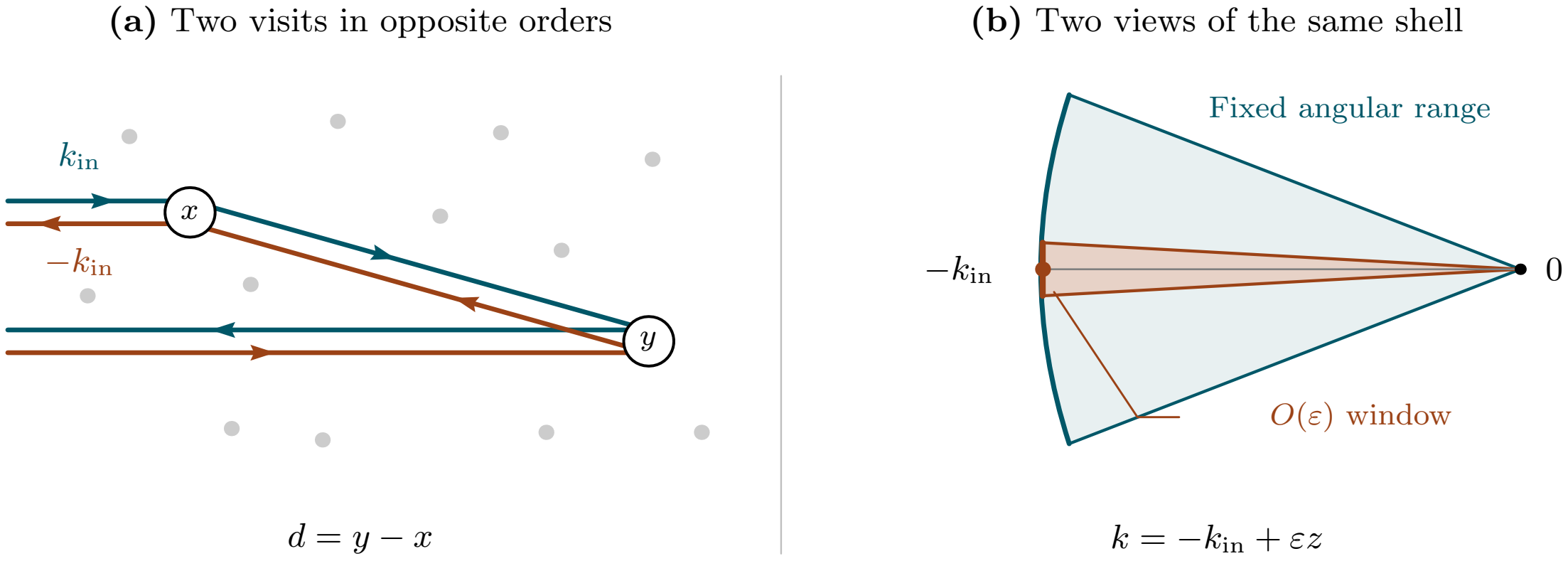
\begin{figure*}[!htb]
\centering
\setlength{\unitlength}{1bp}
\begin{picture}(432,154)
\small
\figlabel{102}{144}{\textbf{(a)} Two visits in opposite orders}
\figlabel{328}{144}{\textbf{(b)} Two views of the same shell}
\figstroke{black!25}{0.45 w 213 4 m 213 130 l S}
\put(4,20){\begin{picture}(0,0)
  {\cloudpoints
   \figdot{135}{95}{4}\figdot{88}{14}{4}}
  \figstroke{ray}{1.25 w 5 77 m 53 77 l 174 43 l 5 43 l S}
  \figarrow{30}{77}{0}{ray}\figarrow{104}{62.7}{-15.7}{ray}
  \figarrow{62}{43}{180}{ray}
  \figstroke{partner}{1.25 w 5 37 m 174 37 l 53 71 l 5 71 l S}
  \figarrow{72}{37}{0}{partner}\figarrow{126}{50.5}{164.3}{partner}
  \figarrow{16}{71}{180}{partner}
  \site{53}{74}{$x$}\site{174}{40}{$y$}
  \figlabel{24}{89}{\color{ray}$\kv$}
  \figlabel{24}{61}{\color{partner}$-\kv$}
\end{picture}}
\figlabel{102}{8}{$d=y-x$}
\figstroke{ray!9}{408 79 m 289 125 l 279 94 279 64 289 33 c h f}
\figstroke{ray}{0.8 w 289 125 m 408 79 l 289 33 l S
                1.3 w 289 125 m 279 94 279 64 289 33 c S}
\figstroke{partner!24}{408 79 m 282 86 l 282 72 l h f}
\figstroke{partner}{0.8 w 282 86 m 408 79 l 282 72 l S
                   1.6 w 282 86 m 282 72 l S}
\figstroke{black!50}{0.5 w 282 79 m 408 79 l S}
\figdot{408}{79}{3}\figlabel{417}{79}{$0$}
{\color{partner}\figdot{282}{79}{4}}
\figlabel{260}{79}{$-\kv$}
\figlabel{363}{121}{\color{ray}\footnotesize Fixed angular range}
\figstroke{partner}{0.55 w 285 73 m 307 40 l 318 40 l S}
\figlabel{366}{40}{\color{partner}\footnotesize $O(\eps)$ window}
\figlabel{328}{8}{$k=-\kv+\eps z$}
\end{picture}
\caption{Origin of the angular scale. (a) The paths through
$x$ and $y$ have the same internal length. The parallel rays are
offset for clarity. (b) Near opposition, the relative phase
$e^{-\ii z\cdot d}$ resolves their separation $d=y-x$. In
Fig.~\ref{fig:apparatus} these are sites 1 and 4.}\label{fig:resolutions}
\end{figure*}

Consider the pair in Fig.~\ref{fig:resolutions}. One wave visits
particles $x,y$ in that order and the other visits $y,x$. The
internal distances agree, so their propagation phases cancel
in the product of one amplitude with the conjugate of the other.
For incident and outgoing wave vectors
$\kv/\eps$ and $k_{\rm out}/\eps$, the relative phase on the
external legs is
\begin{equation}\label{eq:two-site}
 \exp\!\left(\frac{\ii}{\eps}
   (\kv+k_{\mathrm{out}})\cdot(x-y)\right).
\end{equation}
Across a fixed momentum window this factor oscillates rapidly
as $\eps$ decreases. In the backward window
$k_{\rm out}=-\kv+\eps z$ it reduces to $e^{-\ii z\cdot d}$,
where $d=y-x$. Multiply the incident envelope by
$e^{\ii Rh\cdot x}$ with $h\perp\kv$ and $R$ real. The extra
phase factor is $e^{\ii Rh\cdot(x-y)}=e^{-\ii Rh\cdot d}$.
The shift of the incident momentum is $\eps Rh$ on the
transport scale. For this pair of waves the effect in
the cone is to replace $z$ by $z+Rh$.

The peaks observed by Van Albada and Lagendijk~\cite{VanAlbadaLagendijk1985}
and Wolf and Maret~\cite{WolfMaret1985} are a signature of
reciprocal paths. Mishchenko's microphysical theory
\cite{Mishchenko2008,MishchenkoTravisLacis2006} traces both
transport and CBS to Maxwell scattering. Ladder diagrams pair
equal visit orders. Maximally crossed (cyclical) diagrams pair
a multiple-scattering path with its reverse.

For two waves visiting $n$ distinct particles once each, these
pairings account for at most two of the $n!$ relative orderings.
Spohn~\cite[p.~3, following (1.4)]{Spohn} highlighted the
difficulty of controlling the rest for a weak random potential.
Here the Maxwell evolution also includes repeated visits and
overlapping particles.

We follow each orthogonal component of the random Maxwell field
through both observations (Table~\ref{tab:orders}). The dispersion
relation and the detector resolution together select the
surviving pairings. Because these pairs sample the incident pulse
at different separations, we can use its phase to isolate an
interference signal that the entire limiting radiance history
leaves undetermined.

\section{Two observations of one Maxwell field}\label{sec:experiment}

For each realization of the cloud we propagate a prescribed
pulse to time $T$. Both detectors act on the same electric
and magnetic fields at that instant. Neither influences the
propagation. We compare the ensemble means of these readings
as we vary the preparation of the pulse.

We work in units in which the background wave speed and
permeability are one. The particles share a smooth profile
$\chi$ in body coordinates, a dielectric contrast $c$, and
a conductivity parameter $\sigma$. Write
$S=(\chi,c,\sigma)$ and fix a frequency band in particle units,
\begin{equation}\label{eq:particle}
 \begin{gathered}
 \chi\in C_c^\infty(\R^3;\R),\qquad
 \chi\geq0,\quad \chi\not\equiv0,\\
 c>0,\quad \sigma\geq0,\qquad I=[a,b_+],\quad 0<a<b_+ .
 \end{gathered}
\end{equation}
Let $g\in\SO$ rotate the body frame into the
laboratory frame. For a locally finite configuration $Y$ of marked
centers $(y,g)$ and a length $\ell>0$, set
\[
 \begin{gathered}
 \Theta_{\ell,Y}(x)=\sum_{(y,g)\in Y}\chi\bigl(g^{-1}(x-y)/\ell\bigr),\\
 q=1+c\Theta_{\ell,Y},\qquad \gamma=\frac{\sigma}{\ell}\Theta_{\ell,Y}.
 \end{gathered}
\]

Profiles add where particles overlap. The factor $1/\ell$
in the conductivity $\gamma$ keeps the ratio of conduction to
displacement current, $\sigma\Theta_{\ell,Y}/(\kappa q)$ at
frequency $\kappa/\ell$, fixed inside a rescaled particle.
The case $\sigma=0$ describes a lossless dielectric.

Set $\ell=\eps L$ for fixed $L>0$. On a common probability
space $(\Omega,\mathcal A,\Prob)$ the cloud $X_\eps$ at each
$\eps>0$ is a Poisson process with intensity
\begin{equation}\label{eq:marked-cloud}
 \frac{\rho}{\eps^2 L^3}\,\dd y\,\marklaw(\dd g),
 \qquad (y,g)\in\R^3\times\SO .
\end{equation}

Here $\rho\ge0$ is fixed. The rotations are independent
draws from any common probability law $\marklaw$. Each particle retains its
orientation at every visit. The density $n_0=\rho/(\eps^2L^3)$
gives two scales,
\[
 n_0\ell^3=\rho\eps,\qquad n_0\ell^2T=\rho T/L .
\]
Let $V_\chi$ be the volume of $\{x:\chi(x)>0\}$. The number of
particles covering a given point has Poisson mean $\rho\eps V_\chi$,
since rotations preserve volume. The occupied fraction is therefore
$1-\exp(-\rho\eps V_\chi)$ for every orientation law. It vanishes
even as a tube of cross section $\ell^2$ and length $T$ encounters
$\rho T/L$ centers on average.

In each realization the physical field
$\phys_\eps=(E_\eps,H_\eps)$ satisfies
\begin{equation}\label{eq:physical-evolution}
 \begin{aligned}
 q\partial_t E&=\nabla\times H-\gamma E,\\
 \partial_t H&=-\nabla\times E,\qquad
 (qE,H)|_{t=0}=v_\eps .
 \end{aligned}
\end{equation}
The two blocks of the deterministic incident signal $v_\eps$
are divergence free. Equation~\eqref{eq:physical-evolution}
prescribes the initial displacement $qE$ and magnetic field
$H$. The initial electric field $E$ therefore depends on the
same random medium that governs its propagation
(Appendix~\ref{sec:preparation}).

Write $x=\mathbf r$, $s(k)=k/|k|$ for $k\ne0$, $s(0)=0$,
$P_s=I_3-ss^\trans$, $J(s)v=s\times v$ and $B_s v=(v,J(s)v)$.
Our reference pulse has carrier $\kv$ in the interior of
$\mathcal K=\{k:a\le L|k|\le b_+\}$, transverse electric
polarization $e$ and envelope $\varphi$. In angular wave numbers
its incident signal, with
$\widehat v(p)=\int e^{-\ii p\cdot x}v(x)\dd x$, is
\begin{equation}\label{eq:signal-beam}
 \widehat v_\eps(p)=\1_{\mathcal K}(\eps p)
 \widehat\varphi(p-\kv/\eps) B_{s(p)}P_{s(p)}e .
\end{equation}
The Schwartz envelope $\varphi$ has compact Fourier support.
At sufficiently small $\eps$ the band cutoff is one throughout
the translated support. The projection keeps the polarization
transverse at each momentum.

The first detector resolves position $x$ and scaled momentum
$k=\eps p$. For instance, $A(x,k)=w_x(x)w_k(k)
\diag(e_{\rm det} e_{\rm det}^*,0)$ selects polarization $e_{\rm det}$
in smooth compact windows, with $w_k$ supported away from zero.
For a field $U$ the general reading is
\[
 \Weyl_\eps[A](U)=
 \int_{\R^6}\tr\bigl(A(x,k)W_\eps[U](x,k)\bigr)\dd x\dd k ,
\]
where $W_\eps$ is the Wigner matrix of Eq.~\eqref{eq:wigner}.
This class includes signed phase-space tests. In particular,
the Wigner distribution at finite wavelength need not be
pointwise positive.

The second detector integrates over position and resolves
the offset $z=p+\kv/\eps$ from the backward carrier,
\begin{equation}\label{eq:cone}
 \Cone_\eps[\kv,b](U)
   =\eps^{-2}\int_{\R^3}\tr\!\left(
       b(p+\kv/\eps)\,\widehat U(p)\widehat U(p)^*\right)\dd\widehat p ,
\end{equation}
with $\dd\widehat p=(2\pi)^{-3}\dd p$. Both $A$ and $b$ are
Schwartz $6\times6$ matrix tests.
To see why the multiplier is $\eps^{-2}$, write
$z=z_\parallel\om+z_\perp$, $\om=s(\kv)$. At bounded $z$,
\[
 s(-\kv+\eps z)=-\om+\eps z_\perp/|\kv|+O(\eps^2).
\]
A \emph{fixed backward window} thus holds $b$ fixed in $z$.
Its transverse extent corresponds to a solid angle of order
$\eps^2$, while $z_\parallel$ resolves the wave-number spread
along the beam. A transverse phase gradient shifts the angular
pattern. A longitudinal gradient shifts the pulse within the
wave-number band. Both shifts are finite in $z$.
For example, taking $b$ to be a nonnegative window times
$\diag(e_{\rm det} e_{\rm det}^*,0)$ selects the energy in
$e_{\rm det}^*E$. The factor $\eps^{-2}$ makes a finite contrast
per unit solid angle visible in a window carrying vanishing energy.

A single expansion of the field makes the two measurements
comparable order by order. Its orthogonal components resolve
the dependence on the Poisson cloud. Order zero is the mean
field. Order one describes the effect of individual sites,
and order two the additional effect of pairs. Order $n$ counts
distinct marked sites, so a return to a site need not increase
the order.

Write $\Pi_{\eps,n}$ for the projection and put
\[
 q_{\eps,n}^Q(T)=
 \E Q_\eps\bigl(\Pi_{\eps,n}\phys_\eps(T)\bigr),
 \quad Q_\eps=\Weyl_\eps[A]\ \text{or}\ \Cone_\eps[\kv,b].
\]
Each row of Table~\ref{tab:orders} uses the same projection for
both detectors. Orthogonality and completeness give
$\E Q_\eps(\phys_\eps(T))=\sum_n q_{\eps,n}^Q(T)$ at every
wavelength (Appendix~\ref{sec:statistics}).

\begin{table}[!htb]
\caption{Two limiting readings of each Poisson component
of the same Maxwell field for the reference pulse.}\label{tab:orders}
\centering
\tablespacing
\begin{tabular}{@{}ccc@{}}
\toprule
Poisson order & Fixed Weyl symbol & Magnified backward cone\\
\midrule
$0$ & $C_0$ & $0$\\
$1$ & $C_1$ & $\Lorder{1}$\\
$n\geq2$ & $C_n$ & $\Lorder{n}+\Corder{n}$\\
\bottomrule
\end{tabular}
\end{table}

In the transport column $C_n$ describes $n$ collisions.
In the backward cone $\Lorder{n}$ pairs equal visit orders
and $\Corder{n}$ pairs a path with its reverse. A single
visit is its own reverse and is counted once. For a reference
pulse the contribution of the mean field to a fixed backward
window decays faster than every power of $\eps$, uniformly
for all $T\ge0$ [Eq.~\eqref{eq:coherent-beam}]. CBS thus
arises from interference \emph{within the fluctuations}
about the mean, starting at order two.

Summing the columns gives the two predictions for the pulse.
Let $f_A$ be the solution of the adjoint VRTE for the
analyzer $A$ and let $\LaD$ and $\Rev$ denote the ladder and
reversed sums. The incident ray carries the local coherency
$|\varphi(x)|^2ee^*$. Uniformly on any fixed $[0,T_*]$,
\begin{equation}\label{eq:preview}
 \begin{aligned}
 \E\,\Weyl_\eps[A](\phys_\eps(T))
   &\longrightarrow
    \int_{\R^3}|\varphi(x)|^2 e^* f_A(T,x,\kv)e\dd x,\\
 \E\,\Cone_\eps[\kv,b](\phys_\eps(T))
   &\longrightarrow \LaD[b;T]+\Rev[b;T].
 \end{aligned}
\end{equation}

Only the local intensity of the envelope enters transport.
The cone signal also depends on the coherence between pairs
of points. These two kinds of information lead to independent
hypotheses for more general illuminations
(Appendix~\ref{sec:preparation}).

For transport, a band-limited family of bounded energy with
incoming matrix Wigner measure $\mu$ gives the prediction
$r_n^Q=C_n(A,T)$. For the cone, we compare the incident
matrix power spectrum with a finite family of reference
spectra at $\kv$. The coefficient errors must vanish and
the unmatched energy must be $o(\eps^2)$. This calibration
$\mathfrak c$ gives $r_n^Q=B_n(\mathfrak c,b,T)$ by combining
the corresponding entries in the last column of
Table~\ref{tab:orders}.

\begin{theorem}[Unified kinetic limit]\label{recorded-orders}
For the body and cloud of Eqs.~\eqref{eq:particle} and
\eqref{eq:marked-cloud}, a single scattering amplitude recovered
from the isolated body determines both predictions for every
orientation law and fixed density parameter. For each fixed
test $A$ or $b$ with the corresponding incident data and every
$0<T_*<\infty$, as $\eps\downarrow0$,
\begin{equation}\label{eq:main}
 \begin{aligned}
 \sup_{0\le T\le T_*}\sum_{n\ge0}
    \bigl|q_{\eps,n}^{Q}(T)-r_n^Q(T)\bigr|&\longrightarrow0,\\
 \sup_{0\le T\le T_*}\left|\E Q_\eps(\phys_\eps(T))-
       \sum_{n\ge0}r_n^Q(T)\right|&\longrightarrow0 .
 \end{aligned}
\end{equation}

When both hypotheses hold, the two laws use the same
projections of the same field. On the band the adjoint VRTE
has a unique mild solution bounded on finite time intervals.
Its transverse response gives the direct and diffuse Stokes
equations in weak form.\label{stokes-law} The limits also hold for the energy
variable $\Psi_\eps=(\sqrt q\,E_\eps,H_\eps)$.
\end{theorem}

The Poisson decomposition fixes the common order before any
paths are identified. Equation~\eqref{eq:main} compares the
two laws without relying on cancellation between orders,
even at large optical depth. Under both incident conditions
we have joint convergence in $\ell^1(\N_0;\C^2)$. Uniform
summability of the prediction tails on $[0,T_*]$ lets any
common cutoff $N(\eps)\to\infty$ recover both means.

At preparation only the initial transport term survives.
Along every nonnegative $T_\eps\to0$ the sum of absolute cone
readings and the full mean both vanish. For a reference pulse on the
scale of an optical period, $0\le T\le H_0\eps$, both are
$O(\eps^2)$ even for lossless particles
[Eq.~\eqref{eq:early-price}].

The two pairings in Table~\ref{tab:orders} exhaust the
possibilities at double scattering. Their persistence as the
only contributing pairings at every higher order follows
from the geometry of Maxwell propagation.

\section{Interference after disorder averaging}\label{sec:selection}

Two waves visiting the same particles encounter the same
orientations and positions, even in reverse order. Averaging
over the orientations assigns a polarization weight to the
pair. Averaging over positions matches momentum transfers.
The dispersion relation then restricts which visit orders
can contribute.

\begin{figure*}[tb]
\centering
\setlength{\unitlength}{1bp}
\newcommand{\partnerpath}[1]{%
  \scalebox{.67}{\begin{picture}(196,108)
    {\cloudpoints}
    #1\foursites
  \end{picture}}}
\newcommand{\frequencyshell}[3]{%
  \put(#1,#2){\color{#3}\pdfliteral{q 1 w
   23 0 m 23 12.703 12.703 23 0 23 c -12.703 23 -23 12.703 -23 0 c
   -23 -12.703 -12.703 -23 0 -23 c 12.703 -23 23 -12.703 23 0 c S Q}}}
\begin{picture}(432,359)(0,-5)
\small
\figstroke{black!22}{0.5 w 143 81 m 143 349 l 289 81 m 289 349 l
                    0 76 m 432 76 l S}
\figlabel{70}{341}{\textbf{(a)} Ladder}
\figlabel{216}{341}{\textbf{(b)} Maximally crossed}
\figlabel{362}{341}{\textbf{(c)} Interior exchange}
\put(4,258){\partnerpath{%
  \figstroke{partner}{1.7 w 5 74 m 53 74 l 135 95 l 88 14 l 174 40 l 5 40 l S}
  \figarrow{27}{74}{0}{partner}\figarrow{94}{84.5}{14.4}{partner}
  \figarrow{116}{62.25}{-120.1}{partner}\figarrow{131}{27}{16.8}{partner}
  \figarrow{37}{40}{180}{partner}}}
\put(150,258){\partnerpath{%
  \figstroke{partner}{1.7 w 5 40 m 174 40 l 88 14 l 135 95 l 53 74 l 5 74 l S}
  \figarrow{37}{40}{0}{partner}\figarrow{131}{27}{196.8}{partner}
  \figarrow{116}{62.25}{59.9}{partner}\figarrow{94}{84.5}{194.4}{partner}
  \figarrow{27}{74}{180}{partner}}}
\put(296,258){\partnerpath{%
  \figstroke{partner}{1.7 w 5 74 m 53 74 l 88 14 l 135 95 l 174 40 l 5 40 l S}
  \figarrow{27}{74}{0}{partner}\figarrow{64}{55.14}{-59.7}{partner}
  \figarrow{116}{62.25}{59.9}{partner}\figarrow{154.5}{67.5}{-54.7}{partner}
  \figarrow{37}{40}{180}{partner}}}
\put(9,191){\ladderdiagram}
\put(155,191){\crosseddiagram}
\put(301,191){\turndiagram}
\figlabel{70}{170}{$p'_j=p_j$}
\figlabel{216}{170}{$p'_{4-j}=-p_j$}
\figlabel{362}{170}{$p'_2=p_1-p_2+p_3$}
\frequencyshell{70}{131}{ray}
\frequencyshell{216}{131}{ray}
\frequencyshell{348}{131}{ray}
\frequencyshell{376}{131}{partner}
\figstroke{ray}{1 w 70 131 m 88.4 144.8 l 216 131 m 234.4 144.8 l S}
\figarrow{84}{141.5}{36.9}{ray}\figarrow{230}{141.5}{36.9}{ray}
\figstroke{partner}{1 w 216 131 m 197.6 117.2 l S}
\figarrow{202}{120.5}{216.9}{partner}
\figstroke{black!70}{0.7 w 348 131 m 376 131 l S}
\figarrow{371}{131}{0}{black!70}
\figdot{70}{131}{3}\figdot{216}{131}{3}
\figdot{348}{131}{3}\figdot{376}{131}{3}
\figdot{362}{149.25}{4}\figdot{362}{112.75}{4}
\figlabel{70}{92}{\footnotesize Full shell}
\figlabel{216}{92}{\footnotesize Full shell at opposition}
\figstroke{black!60}{.5 w 346 131 m 329 131 l 319 141 l S}
\figlabel{312}{146}{\scriptsize $p_2-p_3$}
\figlabel{362}{92}{\footnotesize Shell intersection}
\figlabel{43}{56}{\textbf{(d)} Any order}
\figlabel{43}{31}{$n\geq 3$}
\figstroke{black!50}{.7 w [2 2.5] 0 d 100 41 m 230 41 l S}
\figlabel{92}{41}{$\cutindex$}
\figstroke{ray}{1.2 w 118 21 m 165 62 l 212 28 l S}
{\color{ray}\figdot{118}{21}{5}}{\color{ray}\figdot{165}{62}{5}}
{\color{ray}\figdot{212}{28}{5}}
\figlabel{103}{22}{$\cdots$}\figlabel{227}{28}{$\cdots$}
\figlabel{118}{7}{$j$}\figlabel{165}{7}{$j+1$}\figlabel{212}{7}{$j+2$}
\figlabel{341}{56}{\footnotesize Membership in the first $\cutindex$ visits}
\figlabel{341}{36}{$(1,0,1)\ \longmapsto\ (+1,-1)$}
\figlabel{341}{14}{$p'_{\cutindex}=p_j-p_{j+1}+d_{\rm cut}$}
\end{picture}
\caption{From a pairing to its resonance geometry. For the sites in
Fig.~\ref{fig:apparatus}, the top row shows three partner paths
for the reference order $1,2,3,4$. Read both
solid lines of each diagram from left to right. Dashed lines match
visits to the same center. At exact opposition
the six-crossing pairing in (b) preserves the entire shell.
In (c) the shell centers differ by $p_2-p_3$ and the two dots
off the center line mark a section of the intersection circle.
In (d) the height is the partner position $\varpi^{-1}(i)$.
The cut at a local maximum gives adjacent coefficients
$+1,-1$ in Eq.~\eqref{eq:cut}, with all remaining terms
collected in $d_{\rm cut}$. A local minimum reverses the signs.}\label{fig:shells}
\end{figure*}
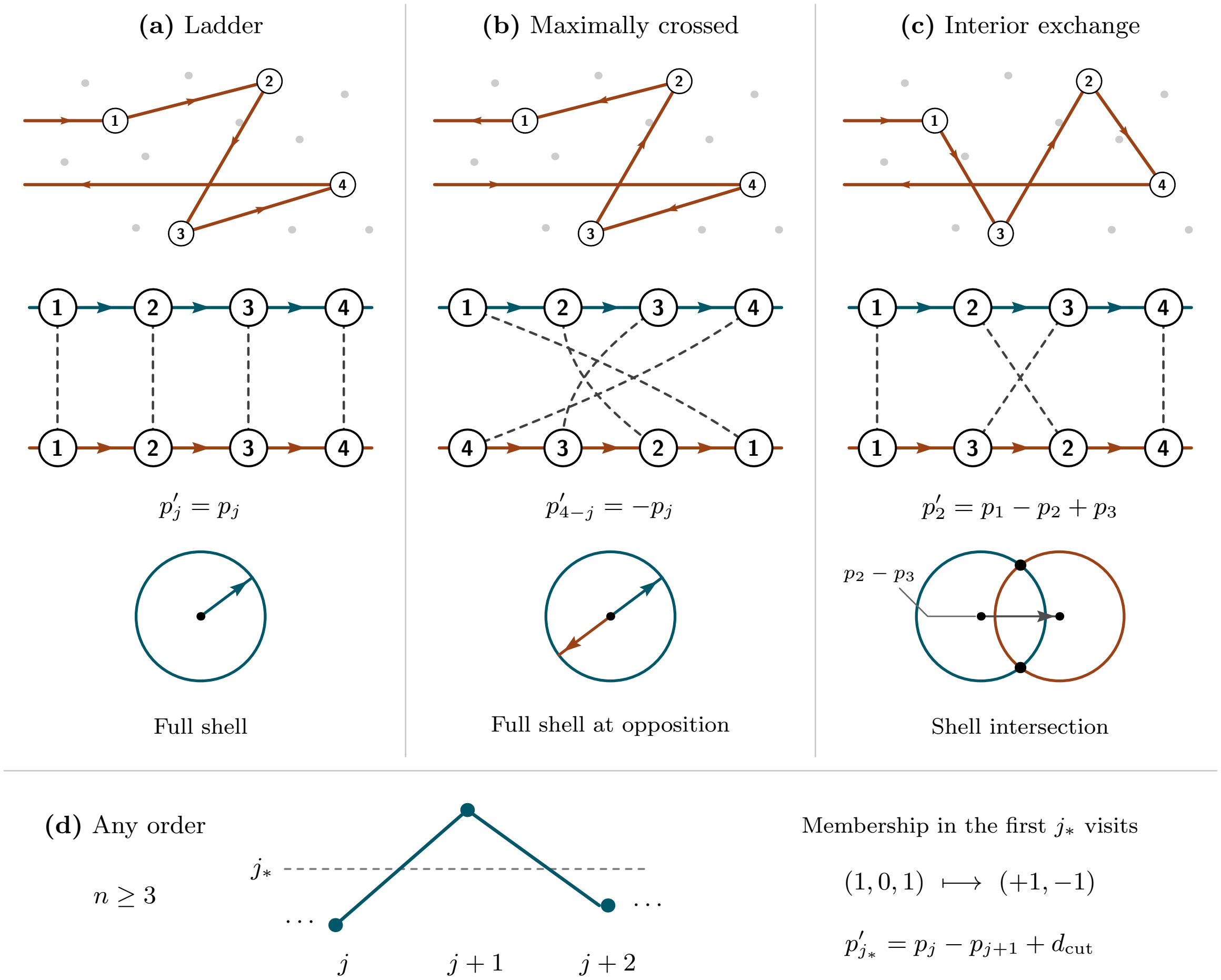

Let $F_\kappa(s,s')$ be the transverse scattering amplitude of
the isolated body for incidence along $s'$ and observation along
$s$ at frequency $\kappa$ in particle units. A particle rotated
by $g$ has laboratory amplitude
\begin{equation}\label{eq:rotation}
 F_{\kappa,g}(s,s')=g F_\kappa(g^{-1}s,g^{-1}s')g^\trans .
\end{equation}

One body-frame response suffices for every orientation law.
Equation~\eqref{eq:record-rate} gives the accuracy attainable
with a finite record of that response.

In Mishchenko's derivation of the VRTE~\cite{Mishchenko2002},
extinction depends on the mean forward amplitude and
scattering on a mean product of amplitudes. For a collision
with transverse amplitude matrix $\Scat_g$, the gain acts
on the incident coherency $\StJ$ by
\[
 \StJ\longmapsto\av{\Scat_g\StJ\Scat_g^*},
\]
where the brackets denote the orientation average. Both
factors use the same rotation. In a scalar channel with two
equiprobable amplitudes $a_1,a_2$, averaging before squaring
would lose $|a_1-a_2|^2/4$ of the intensity. The same rotation
also enters both amplitudes when the waves reverse their paths.

Doicu and Mishchenko~\cite{DM2} express this distinction
through the Dyson equation for the coherent field and the
Bethe--Salpeter equation for the field correlation. In the
latter, the ladder approximation pairs visits to the same
particles in the same order. Its iteration in the sparse,
far-field regime gives the VRTE.

The transport column of Table~\ref{tab:orders} recovers
the classical direct and diffuse equations
\cite[Eqs.~(8.10.5) and (8.10.6)]{MishchenkoTravisLacis2006}.
Order zero propagates the direct beam with extinction. The
first collision supplies the source $n_0\StZ\StI_{\rm c}$ in
Eq.~\eqref{eq:classical-vrte}. Each further collision scatters
the diffuse light. Scattering and extinction cross sections
both scale as $\ell^2$,
leaving $n_0\ell^2=\rho/L$ in both coefficients.
Appendix~\ref{sec:vertex} gives the Stokes conventions and
the weak form of these equations.

To see which pairs retain these polarization weights after
averaging over positions, follow the momenta in
Fig.~\ref{fig:shells}. Label the sites in the order of
visits on the first path. Let
$p_0,\ldots,p_n$ be the successive momenta in units of
$\ell^{-1}$ and use primes for the partner. Each transfer
contributes a phase proportional to the particle position.
Averaging the product of amplitudes over this position matches
the two transfers at that site. A momentum detector pairs
equal outgoing momenta. Subtracting the same total transfer
therefore gives equal incoming momenta.

\begin{figure*}[tb]
\centering
\setlength{\unitlength}{1bp}
\newcommand{\weightcurve}{0 39 m
    4.89 39 9.77 37.11 14.66 34 c
    19.55 30.9 24.43 26.66 29.32 22.54 c
    34.21 18.42 39.1 14.47 43.98 11.36 c
    48.87 8.24 53.76 5.94 58.64 4.35 c
    63.53 2.76 68.42 1.85 73.3 1.27 c
    78.19 0.69 83.08 0.43 87.96 0.28 c S}
\newcommand{\coarsecurve}{0 39 m
    0.92 39 1.83 34.72 2.75 27.44 c
    3.67 20.17 4.58 10.02 5.5 0 c
    6.41 -10.02 7.33 -19.75 8.25 -26.41 c
    9.16 -33.07 10.08 -36.57 11 -36.11 c
    11.91 -35.64 12.83 -31.24 13.74 -24.45 c
    14.66 -17.65 15.58 -8.58 16.49 0 c
    17.41 8.58 18.33 16.57 19.24 21.78 c
    20.16 26.99 21.07 29.39 21.99 28.65 c
    22.91 27.91 23.82 24.09 24.74 18.66 c
    25.66 13.24 26.57 6.31 27.49 0 c
    28.41 -6.31 29.32 -11.91 30.24 -15.39 c
    31.15 -18.88 32.07 -20.24 32.99 -19.48 c
    33.9 -18.73 34.82 -15.92 35.74 -12.21 c
    36.65 -8.51 37.57 -3.97 38.48 0 c
    39.4 3.97 40.32 7.33 41.23 9.32 c
    42.15 11.32 43.07 11.94 43.98 11.36 c
    44.9 10.77 45.81 9.02 46.73 6.85 c
    47.65 4.68 48.56 2.14 49.48 0 c
    50.4 -2.14 51.31 -3.87 52.23 -4.84 c
    53.15 -5.81 54.06 -6.04 54.98 -5.67 c
    55.89 -5.31 56.81 -4.38 57.73 -3.29 c
    58.64 -2.21 59.56 -0.99 60.48 0 c
    61.39 0.99 62.31 1.75 63.22 2.15 c
    64.14 2.56 65.06 2.62 65.97 2.43 c
    66.89 2.24 67.81 1.82 68.72 1.36 c
    69.64 0.89 70.55 0.39 71.47 0 c
    72.39 -0.39 73.3 -0.68 74.22 -0.82 c
    75.14 -0.97 76.05 -0.97 76.97 -0.89 c
    77.89 -0.81 78.8 -0.65 79.72 -0.48 c
    80.63 -0.31 81.55 -0.13 82.47 0 c
    83.38 0.13 84.3 0.23 85.22 0.27 c
    86.13 0.31 87.05 0.31 87.96 0.28 c S}
\newcommand{\finecurve}{0 39 m
    3.67 39 7.33 36.88 11 33.36 c
    14.66 29.83 18.33 24.99 21.99 20.26 c
    25.66 15.52 29.32 10.96 32.99 7.46 c
    36.65 3.95 40.32 1.49 43.98 0 c
    47.65 -1.49 51.31 -2.04 54.98 -2.17 c
    58.64 -2.3 62.31 -2.02 65.97 -1.72 c
    69.64 -1.41 73.3 -1.08 76.97 -0.82 c
    80.63 -0.57 84.3 -0.4 87.96 -0.28 c S}
\newcommand{\phaseplot}[1]{%
  \begin{picture}(0,0)
   \figstroke{black!40}{0.5 w -92 0 m 92 0 l 0 -43 m 0 44 l S}
   \figstroke{ray}{1.35 w \weightcurve\space -1 0 0 1 0 0 cm \weightcurve}
   \figstroke{partner}{1.05 w #1\space -1 0 0 1 0 0 cm #1}
   \figlabel{97}{0}{$\zeta$}
  \end{picture}}
\begin{picture}(432,243)
\small
\put(12,201){\scalebox{.63}{\begin{picture}(122,50)\ladderdiagram\end{picture}}}
\put(228,201){\scalebox{.63}{\begin{picture}(122,50)\crosseddiagram\end{picture}}}
\figlabel{145}{225}{\color{ray}\textbf{Ladder}}
\figlabel{145}{207}{$g(\zeta)=e^{-\zeta^2/2}$}
\figlabel{369}{225}{\color{partner}\textbf{Maximally crossed}}
\figlabel{369}{207}{$g(\zeta)\cos(\nu\zeta)$}
\figstroke{black!25}{0.55 w 0 189 m 432 189 l S}
\figlabel{107}{174}{\textbf{(a)} Fixed width $\Delta$}
\figlabel{325}{174}{\textbf{(b)} Width $\Delta=\eps w$}
\figstroke{black!25}{0.55 w 216 2 m 216 181 l 0 56 m 432 56 l S}
\put(104,111){\phaseplot{\coarsecurve}}
\put(322,111){\phaseplot{\finecurve}}
\figlabel{107}{40}{\footnotesize Shown at $\nu=8$}
\figlabel{325}{40}{\footnotesize $\nu=w|d_h|=1$}
\figlabel{107}{17}{\color{partner}Phase average $\to 0$ as $\eps\downarrow 0$}
\figlabel{325}{17}{\color{partner}Phase average $=e^{-1/2}$}
\end{picture}
\caption{One displacement, two resolutions. Both panels show the
same two integrands in units of the detector width, with
$\nu=\Delta |d_h|/\eps$. Under $\dd\zeta/\sqrt{2\pi}$ their integrals
are $1$ and $e^{-\nu^2/2}$. At fixed width the oscillations speed up
as $\eps$ decreases. At width $\eps w$ the displacement stays resolved.
The curves illustrate a phase average, independent of any assumed
cone shape.}
\label{fig:averaging}
\end{figure*}
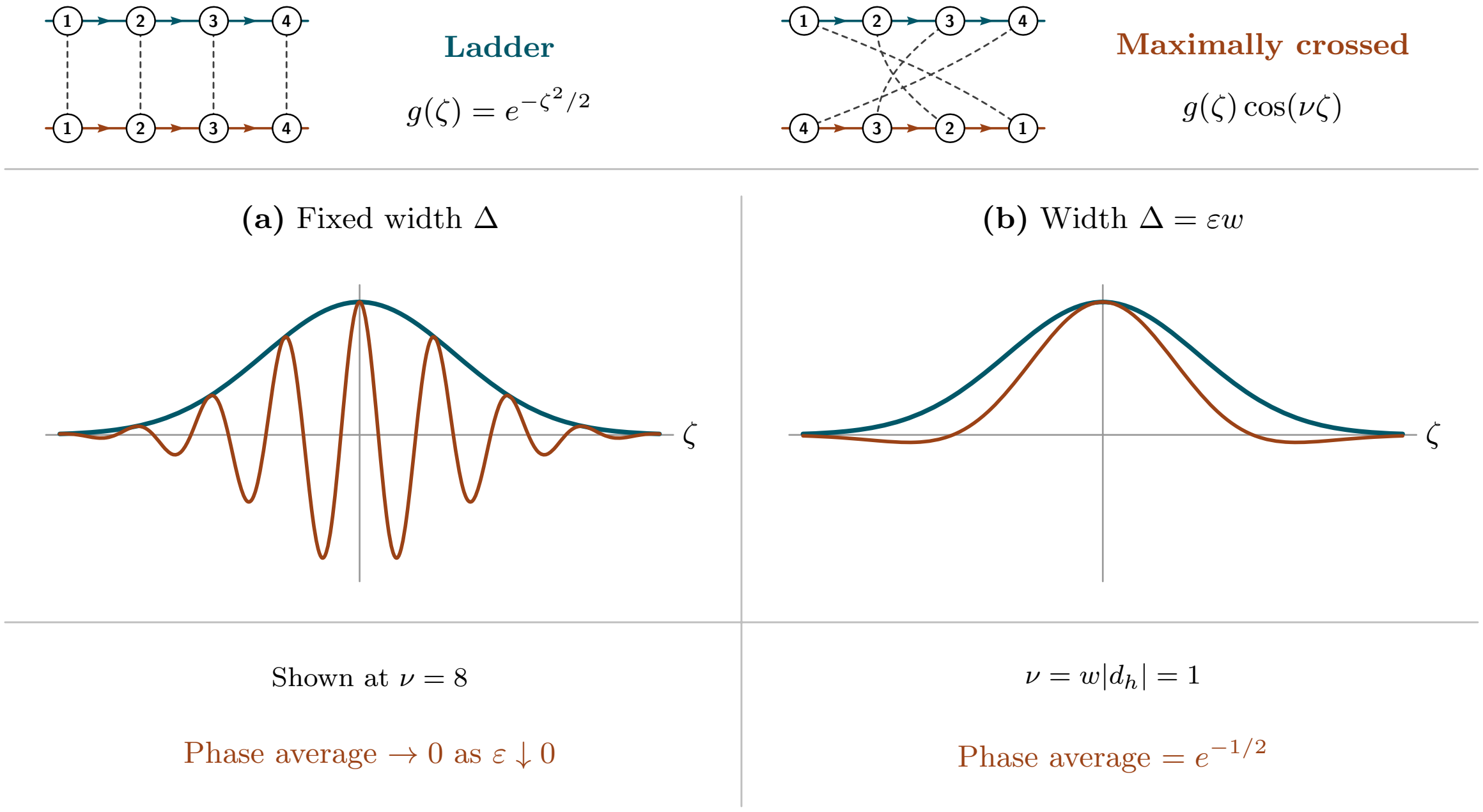

The transverse modes of Maxwell propagation at the carrier
frequency $\kappa=L|\kv|$ satisfy $|p|=\kappa$. A long flight concentrates the
frequency integral near that sphere. In identical order we have
$p'_j=p_j$, so putting one path on shell puts both on shell.
For complete reversal the first $n-j$ transfers of the partner add
up to $p_n-p_j$. Consequently
\begin{equation}\label{eq:reflection}
      p'_{n-j}=p_0+p_n-p_j.
\end{equation}
When $p_n=-p_0$ this map takes the whole sphere onto itself.
The reflected momentum is $-p_j$ for every flight, independently of
its direction and of the number of sites. At a generic outgoing
momentum, reflection about $(p_0+p_n)/2$ gives a displaced sphere.
Only its intersection with the original sphere can still resonate.

Insert two particles between the endpoints
$x$ and $y$ of Fig.~\ref{fig:resolutions} to form the sequence
$1,2,3,4$ with $x=x_1$ and $y=x_4$. In Fig.~\ref{fig:shells}
the two lines of a diagram give the traversal orders of the
amplitude and its conjugate. Connecting equal labels yields a
ladder in (a) and a maximally crossed diagram in (b).

Exchange only the interior sites. In the order $1,3,2,4$
the first and third internal momenta still agree, but
\[
 p'_2=p_0+(p_1-p_0)+(p_3-p_2)=p_1-p_2+p_3 .
\]
Even at exact opposition, $|p_1|=|p_2|=|p_3|=\kappa$ does not imply
$|p'_2|=\kappa$. Fixing $p_2,p_3$ leaves two shells for $p_1$,
with centers displaced by $p_2-p_3$. Their intersection is generically
a circle when $0<|p_2-p_3|<2\kappa$. The additional radial constraint explains
the suppression of the single crossing in panel (c).

Panel (d) extends this observation to any number of sites.
List the positions of the original sites in the partner path.
Unless this list increases throughout or decreases throughout,
it has a local maximum or minimum. Cutting the partner path
at that turn introduces two adjacent momenta with opposite
signs, just as in $p_1-p_2+p_3$. Their shell constraints
can coincide only for exceptional choices of the remaining
momenta.

The resulting selection is exact on the common shell.
With a free outgoing direction, only the original ordering
stays on shell on a set of positive angular measure. Fixing
$p_n=-p_0$ admits one more ordering, full reversal. Each
admitted ordering works for every choice of the free directions.
The polarization weight can still vanish in a particular channel.

The two surviving pairings also share a propagation law.
In the ordered approximation, transposing the reversed chain
puts the particles back in their original order. Reciprocity
then shifts every momentum in that matrix chain by
$-(p_0+p_n)$. The same two-frequency scattering recursion
therefore computes both contributions, even at finite
wavelength [Eqs.~\eqref{eq:reverse-chain} and
\eqref{eq:reverse-dyad}]. No symmetry of the orientation
distribution is needed.

The aperture determines how much of this interference
reaches the detector. Let $t_j$ and $s_j$ denote the macroscopic duration and
direction of flight $j$. The internal flights give the
displacement $d_\pi=\sum_j t_js_j$ from the first particle to
the last. Near opposition the two waves can travel
the same internal distances in reverse order. Their residual
phase depends on $d_\pi$ even when the path has many turns.
For the four sites in Fig.~\ref{fig:shells}(b) this is the
single chord $x_4-x_1$.

For a transverse unit vector $\widehat h$, let
$d_h=\widehat h\cdot d_\pi$. A change $\Delta\zeta\,\widehat h$
in scaled outgoing momentum changes the phase by
$-\Delta\zeta d_h/\eps$ radians. A Gaussian average gives
\[
 \int_{\R} e^{-\ii\Delta\zeta d_h/\eps}
          e^{-\zeta^2/2}\frac{\dd\zeta}{\sqrt{2\pi}}
    =\exp\!\left[-\frac12\left(\frac{\Delta d_h}{\eps}\right)^2\right].
\]
For $d_h\ne0$ the result tends to zero at fixed width
$\Delta>0$. At $\Delta=\eps w$ it equals $e^{-w^2d_h^2/2}$
(Fig.~\ref{fig:averaging}). Thus the angular scale at which
this pair becomes visible records the inverse of its projected
separation. The full profile averages over many such separations
with different polarization weights.

\begin{figure*}[!htb]
\centering
\setlength{\unitlength}{1bp}
\begin{picture}(428,126)
\small
\figstroke{black!3}{26 12 103 103 re f}
\figstroke{black!15}{.4 w 51 12 m 51 115 l 77 12 m 77 115 l
  103 12 m 103 115 l 26 37 m 129 37 l 26 63 m 129 63 l
  26 89 m 129 89 l S}
\figstroke{black!72}{.7 w 26 119 m 26 12 l 133 12 l S}
\figarrow{26}{119}{90}{black!72}\figarrow{133}{12}{0}{black!72}
\figlabel{13}{115}{$x'$}\figlabel{144}{12}{$x$}
\figstroke{ray!12}{26 12 m 32 12 l 129 109 l 129 115 l 123 115 l 26 18 l h f}
\figstroke{ray}{1.35 w 26 12 m 129 115 l S}
{\color{ray}\figdot{51}{37}{4.5}\figdot{77}{63}{4.5}\figdot{103}{89}{4.5}}
\figstroke{partner!48}{.7 w [2.4 2.4] 0 d
   26 27 m 114 115 l 26 59 m 82 115 l
   57 12 m 129 84 l S}
\figstroke{partner}{1.45 w 26 43 m 98 115 l S}
\figarrow{90}{107}{45}{partner}
\figstroke{black!75}{.6 w 51 41 m 51 64 l S}
\figarrow{51}{42}{-90}{black!75}\figarrow{51}{63}{90}{black!75}
\figlabel{59}{53}{$r$}
{\color{partner}\figdot{51}{68}{4.5}}
\figlabel{102}{31}{$K_\eps(x,x')$}
\figstroke{black!22}{.5 w 165 6 m 165 121 l S}
\figlabel{296}{111}{\color{ray}\textbf{Keep the position}}
\figlabel{296}{91}{$K_\eps(x,x)\,\dd x \ \rightharpoonup\ M(\dd x)$}
\figlabel{296}{74}{\footnotesize Transport at the carrier $\kv$}
\figstroke{black!22}{.5 w 181 62 m 411 62 l S}
\figlabel{296}{49}{\color{partner}\textbf{Keep the displacement}}
\figlabel{296}{30}{$\displaystyle\int K_\eps(x,x+r)\,\dd x=\Gamma_\eps(r)$}
\figlabel{296}{9}{\footnotesize Incident spectrum for the backward cone}
\end{picture}
\caption{Two readings of one incident coherence matrix. The axes
show one coordinate of each point. On the diagonal the two points
coincide. Each parallel line has fixed displacement $r=x'-x$.
For a calibrated pulse on the band the diagonal limit supplies
the transport data (Appendix~\ref{sec:preparation}).
Integration along each
parallel gives one value of the autocorrelation.}\label{fig:coherence}
\end{figure*}
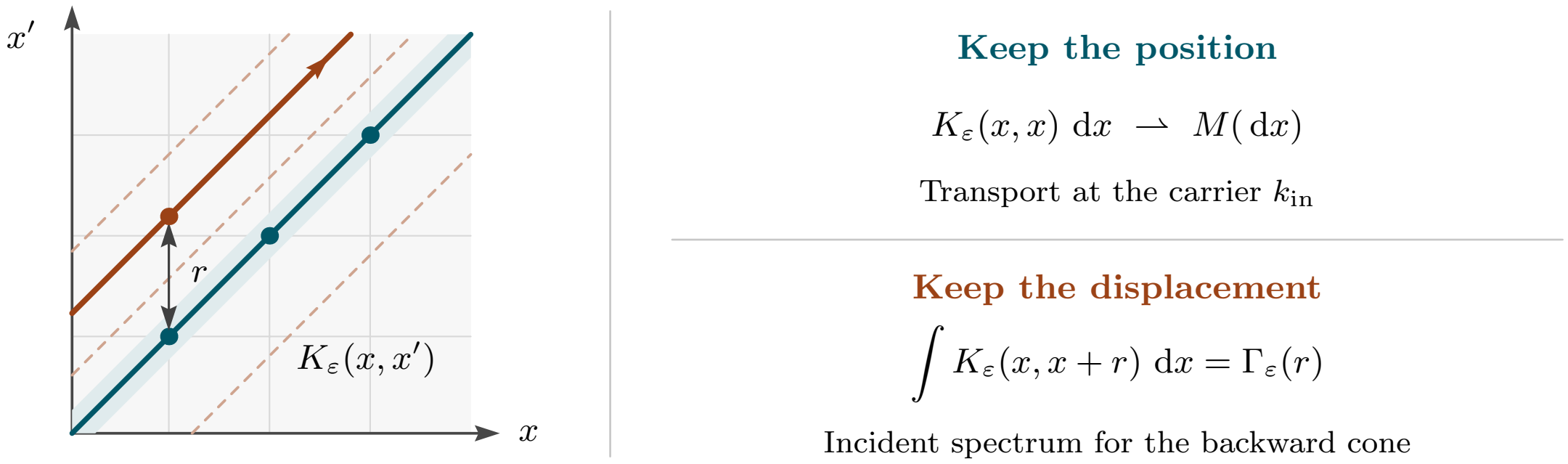

The chord accounts for the transverse phase in
Eq.~\eqref{eq:two-site}. For a finite pulse we must also
locate the two waves at the instant of preparation. Trace
each wave back from its first scatterer along $\om$ for
its entrance time, $u$ or $v$. With equal visit orders the
two waves enter at the same site. With reversed orders the
entry sites are separated by $d_\pi$. The incident points
sampled by the two products are therefore separated by
\begin{equation}\label{eq:separations}
 \begin{aligned}
 r_{\rm L}&=(u-v)\om,\\
 r_{\rm C}&=(u-v)\om+d_\pi .
 \end{aligned}
\end{equation}
A transverse gradient probes only the chord in the second
line. A longitudinal gradient also probes the difference
$u-v$ common to both lines. This distinction determines
which part of the signal remains in a fixed window when
the incident phase is varied.

\section{The information content of radiance}\label{sec:information}

The two preparations in Fig.~\ref{fig:apparatus} agree in every
limiting Stokes measurement at fixed macroscopic resolution.
Since $H=s\times E$ on a ray, they also have the same limiting
directional Poynting--Stokes tensor~\cite{Mishchenko2010Poynting}.
Even a measurement of the physical energy flux in any smooth,
compactly supported spatial window, with no momentum filter,
gives the same limit (Corollaries~\ref{physical-tensor}
and \ref{physical-flux}).

Figure~\ref{fig:coherence} shows how the two observations
sample $K_\eps(x,y)=v_\eps(x)v_\eps(y)^*$. A fixed phase-space
test probes the vicinity of $x=y$. The cone integrates over
position at fixed displacement $r$. In terms of the matrix
power spectrum $\SpecPower_\eps(p)=\widehat v_\eps(p)\widehat v_\eps(p)^*$,
\begin{equation}\label{eq:spatial-correlation}
 \Gamma_\eps(r)
 =\int_{\R^3}K_\eps(x,x+r)\dd x
 =\int_{\R^3}e^{-\ii p\cdot r} \SpecPower_\eps(p)\dd\widehat p .
\end{equation}

For the reference pulse,
$e^{\ii\kv\cdot r/\eps}\Gamma_\eps(r)$ tends to
$\Gamma_\varphi(r)(B_{\om}e)(B_{\om}e)^*$, where
\begin{equation}\label{eq:kernel-intro}
 \Gamma_\varphi(r)=\int_{\R^3}
       \varphi(x)\overline{\varphi(x+r)}\dd x .
\end{equation}
Transport samples $|\varphi(x)|^2$. Each cone pairing
samples $e^{-\ii z\cdot r}\Gamma_\varphi(r)$ at the
separation in Eq.~\eqref{eq:separations}.

More generally, spectral calibration fixes the limiting
autocorrelation after removal of the carrier. The missing
information for transport is spatial. Under the band and energy
bounds of Theorem~\ref{thm:calibrated-wigner}, a calibrated
family has an incoming Wigner measure if and only if
$K_\eps(x,x)\dd x$ converges against Schwartz tests to a finite
positive matrix measure.

\begin{table}[!htb]
\caption{Effects on the incoming Wigner measure and limiting
matrix power spectrum in $\xi=p-\kv/\eps$.}\label{tab:preparations}
\centering
\small
\tablespacing
\setlength{\tabcolsep}{4pt}
\begin{tabular}{@{}lll@{}}
\toprule
Preparation & Wigner limit & Recentered power\\
\midrule
$\varphi(x-x_0)$ & shifted by $x_0$ & unchanged\\
$e^{\ii Rh\cdot x}\varphi(x)$ & unchanged & shifted by $Rh$\\
\bottomrule
\end{tabular}
\end{table}

The two operations in Table~\ref{tab:preparations} separate
these data. Translating a pulse shifts its spatial intensity
while preserving its matrix power spectrum. Every mean
cone order is therefore unchanged even at finite wavelength
[Eq.~\eqref{eq:phase-blind}]. Alternating two translations
can destroy the incoming Wigner limit while preserving the
cone limit (Appendix~\ref{sec:preparation}).

Conversely, a phase ramp preserves the envelope intensity
pointwise. With $W$ a width factor, write
\[
 \varphi_{W,R}(x)=e^{\ii Rh\cdot x}\varphi(x/W),
 \quad h\in\R^3,\quad W\ge1 .
\]
Take $W=1$ for now. For every fixed $Rh$ the momentum
shift $\eps Rh$ disappears on the transport scale. All
limiting transport orders agree with those of the original
pulse. The autocorrelation retains the phase,
\[
 \Gamma_{\varphi_{1,R}}(r)=e^{-\ii Rh\cdot r}\Gamma_\varphi(r).
\]
For $h\perp\om$ this factor is unity on the ladder and
$e^{-\ii Rh\cdot d_\pi}$ on the reversed path. A transverse
ramp can thus distinguish two pulses through interference
alone.

\begin{theorem}[Information beyond radiance]\label{thm:separation}
Suppose $\Rev[b;T]\ne0$ for a nonzero reference beam,
a fixed matrix test $b$ and $T>0$. For any nonzero transverse
$h$ and every sufficiently large fixed $R$, the pulses
$\varphi_{1,0}$ and $\varphi_{1,R}$ on the same cloud have
identical limiting transport histories but different limiting
cone readings at $(b,T)$. For $b\ge0$ these are intensities.
Alternating the pulses as $\eps$ decreases preserves the
transport limit while the mean cone reading fails to converge.
This family admits no finite spectral calibration at any fixed
carrier.
\end{theorem}

To see the separation, increase $R$ along a fixed nonzero
transverse direction. The reversed contribution tends to zero
(Appendix~\ref{sec:measurement-proof}), so its modulus falls
below $|\Rev[b;T]|/2$ for all sufficiently large $R$. The
ladder readings agree. Fixing any such slope and alternating
the preparations gives two distinct subsequential limits.
The distinct limiting spectra also preclude calibration
at any carrier (Appendix~\ref{sec:preparation}).

A positive intensity contrast is possible with aligned
particles and the same linear polarization at incidence and
detection. At exact opposition reciprocity makes the leading
double-scattering weight a squared modulus. For nonexceptional
materials, short positive times and sufficiently small positive
densities, a finite window retains a positive reversed signal
(Proposition~\ref{prop:visibility}). Theorem~\ref{thm:separation}
applies to any orientation law and density for which the
reversed reading is nonzero.

\section{Measuring interference by phase control}\label{sec:measurement}

\begin{figure*}[!htb]
\centering
\setlength{\unitlength}{1bp}
\newcommand{\scanaxes}{%
  \figstroke{ray!10}{91 103 24 34 re 91 42 24 34 re f}
  \figstroke{black!55}{.6 w 91 103 24 34 re 91 42 24 34 re S}
  \figstroke{ray}{.9 w [2.5 1.9] 0 d 29 42 24 34 re S}
  \figstroke{black!65}{.6 w 5 103 m 142 103 l 5 42 m 142 42 l S}
  \figarrow{142}{103}{0}{black!65}\figarrow{142}{42}{0}{black!65}
  \figlabel{151}{103}{$z_h$}\figlabel{151}{42}{$z_h$}
  \figlabel{39}{144}{\scriptsize $R=0$}
  \figlabel{73}{68}{\scriptsize $R>0$}
  \figstroke{partner}{1.15 w 16 131 m 30 131 l S}
  \figstroke{ray}{1.05 w 16 120 m 30 120 l S}
  \figlabel{46}{131}{\color{partner}\footnotesize Total}
  \figlabel{49}{120}{\color{ray}\footnotesize Ladder}
  \figlabel{103}{144}{\scriptsize fixed $b$}
  \figlabel{103}{95}{\scriptsize $0$}
  \figstroke{black!50}{.55 w [1.8 2] 0 d 103 89 m 103 77 l S}
  \figstroke{partner}{.85 w 101 83 m 42 83 l S}
  \figarrow{42}{83}{180}{partner}
  \figlabel{72}{91}{\color{partner}\scriptsize $R|h|$}
  \figlabel{41}{33}{\scriptsize $-R|h|$}
  \figlabel{103}{33}{\scriptsize $0$}}
\newcommand{\transverseprofile}{%
  \figstroke{partner!17}{-25 9 m -8 9 -11 29 0 29 c 11 29 8 9 25 9 c h f}
  \figstroke{partner}{1.15 w -25 9 m -8 9 -11 29 0 29 c 11 29 8 9 25 9 c S}}
\newcommand{\axialprofile}{%
  \figstroke{partner!17}{-34 1 m -11 1 -13 29 0 29 c 13 29 11 1 34 1 c
    14 1 12 13 0 13 c -12 13 -14 1 -34 1 c h f}
  \figstroke{partner}{1.15 w -34 1 m -11 1 -13 29 0 29 c 13 29 11 1 34 1 c S}
  \figstroke{ray}{1.05 w -34 1 m -14 1 -12 13 0 13 c 12 13 14 1 34 1 c S}}
\begin{picture}(478,168)
\small
\figlabel{73}{158}{\textbf{(a)} Reversed paths}
\figlabel{234}{158}{\textbf{(b)} Transverse scan}
\figlabel{397}{158}{\textbf{(c)} Longitudinal scan}
\figstroke{black!25}{.5 w 151 4 m 151 145 l 316 4 m 316 145 l S}
\put(1,53){\scalebox{.76}{\begin{picture}(190,110)
  {\cloudpoints}
  \figstroke{ray}{1.25 w 5 77 m 53 77 l 139 99 l 92 18 l 174 43 l 5 43 l S}
  \figarrow{29}{77}{0}{ray}\figarrow{94}{87.5}{14.35}{ray}
  \figarrow{123}{71.4}{-120.1}{ray}\figarrow{137}{31.7}{16.96}{ray}
  \figarrow{55}{43}{180}{ray}
  \figstroke{partner}{1.25 w 5 37 m 174 37 l 84 10 l 131 91 l 53 71 l 5 71 l S}
  \figarrow{49}{37}{0}{partner}\figarrow{126}{22.6}{196.7}{partner}
  \figarrow{107}{49.6}{59.9}{partner}\figarrow{107}{84.85}{194.4}{partner}
  \figarrow{17}{71}{180}{partner}
  \figstroke{white}{3.5 w 53 74 m 174 40 l S}
  \figstroke{black}{0.9 w [3 2.6] 0 d 53 74 m 174 40 l S}
  \figarrow{153}{45.9}{-15.7}{black}
  \figlabel{94}{55}{$d_\pi$}
  \figstroke{black}{.85 w 16 1 m 16 19 l 16 1 m 39 1 l S}
  \figarrow{16}{19}{90}{black}\figarrow{39}{1}{0}{black}
  \figlabel{16}{28}{$h_\perp$}\figlabel{53}{1}{$\om$}
  \foursites
\end{picture}}}
\figlabel{73}{38}{$d_\pi=x_4-x_1$}
\figlabel{73}{13}{$r_{\rm C}=d_\pi+(u-v)\om$}
\put(156,0){\begin{picture}(0,0)
  \scanaxes
  \put(103,103){\begin{picture}(0,0)\transverseprofile\end{picture}}
  \put(41,42){\begin{picture}(0,0)\transverseprofile\end{picture}}
  \figstroke{ray}{1.05 w 5 112 m 140 112 l 5 51 m 140 51 l S}
  \figlabel{78}{13}{\footnotesize Fixed window $\to\LaD$}
\end{picture}}
\put(320,0){\begin{picture}(0,0)
  \scanaxes
  \put(103,103){\begin{picture}(0,0)\axialprofile\end{picture}}
  \put(41,42){\begin{picture}(0,0)\axialprofile\end{picture}}
  \figlabel{78}{13}{\footnotesize Fixed window $\to 0$}
\end{picture}}
\end{picture}
\caption{Directional selection in a phase scan.
(a) The two waves enter at opposite ends of the same scattering
path. Their initial separation includes the entrance-time difference.
(b) A transverse scan displaces the interference peak across
a constant ladder background. (c) A longitudinal scan moves
both contributions. The curves show schematic sections along
$z_h=z\cdot h/|h|$ in a visible channel. The teal line gives
the ladder contribution and the orange line the total.
The shaded window stays fixed while the dashed window follows
the shift. The indicated limits are taken at large slope
after the kinetic limit.}\label{fig:phase}
\end{figure*}
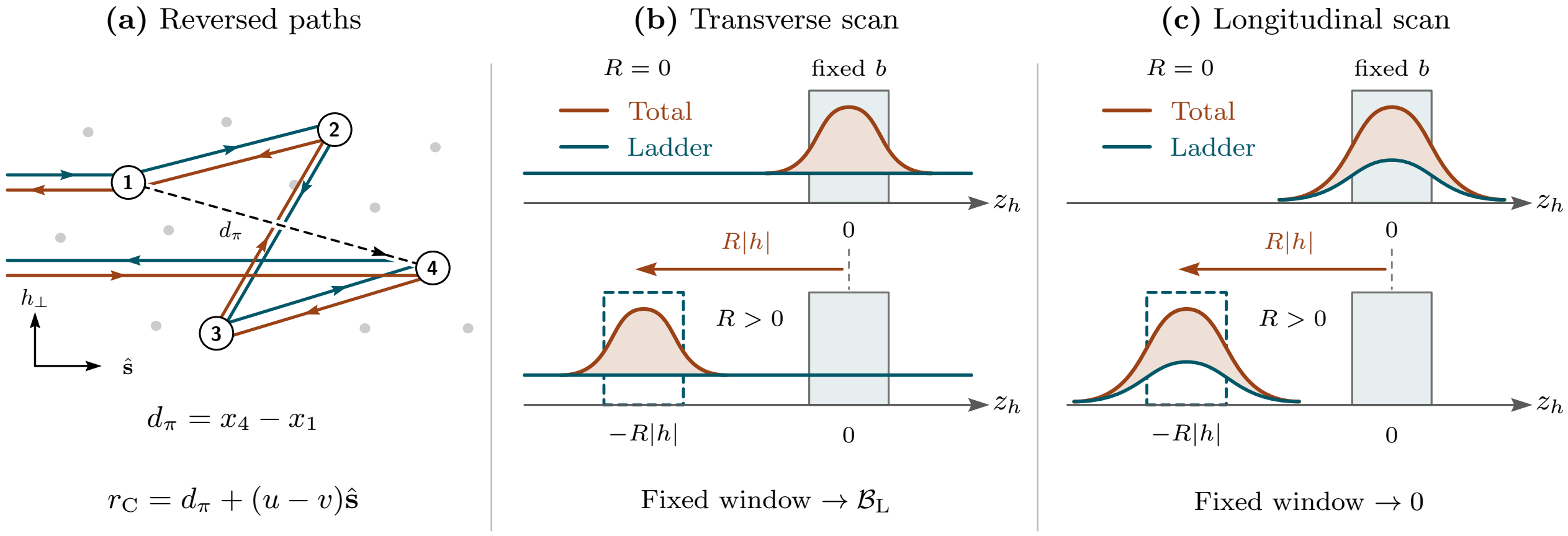

Theorem~\ref{thm:separation} suggests a measurement of the
interference that transport leaves undetermined. Keep the
backward window fixed and subtract the mean reading of the
modulated pulse from that of the original pulse.
The direction of the phase gradient determines what this
difference measures (Fig.~\ref{fig:phase}).

Let $I_\eps(R;b)$ be the mean cone reading of the physical
field at time $T$ for $\varphi_{1,R}(x)=e^{\ii Rh\cdot x}\varphi(x)$.
Write $I_0(R;b)$ for its kinetic limit. The same detector
translated by $z_0\in\R^3$ has test $b_{z_0}(z)=b(z-z_0)$.
At a fixed window we suppress $b$ and write
\[
 \Delta I_\eps(R)=I_\eps(0)-I_\eps(R),\qquad
 I_0(R)=\LaD^{(R)}+\Rev^{(R)} .
\]
Below, $\LaD$ and $\Rev$ without a superscript refer to the
original pulse at this window and time.

The phase ramp acts on the displacement $r$ in
Eq.~\eqref{eq:separations}. For either pairing,
\[
 e^{-\ii z\cdot r}\Gamma_{\varphi_{1,R}}(r)
   =e^{-\ii(z+Rh)\cdot r}\Gamma_\varphi(r).
\]
All other factors in Eq.~\eqref{eq:path-profile} are unchanged.
Thus the full polarization matrix translates at each order,
even before averaging over orientations,
\begin{equation}\label{eq:modulation}
 D^{\alpha}_{n,R}(z)=D^{\alpha}_{n,0}(z+Rh).
\end{equation}
Changing variables gives $I_0(R;b_{z_0})=I_0(0;b_{z_0+Rh})$.
A transverse shift leaves the ladder constant along the scan.
A longitudinal component introduces a phase proportional to
$u-v$ in both pairings. As this component grows, averaging
over the entrance times suppresses both contributions in the
fixed window (Appendix~\ref{sec:measurement-proof}).

\begin{theorem}[Directional selection by a phase gradient]
\label{thm:contrast}
For the reference pulse \eqref{eq:signal-beam}, fix any
orientation law, $\rho\ge0$, $T\ge0$ and a cone test $b$.
At each fixed $Rh\in\R^3$, the modulated and original pulses
have identical limiting transport histories, order by order,
for every fixed macroscopic test. In the cone a window
that follows the shift in Eq.~\eqref{eq:modulation} recovers
each pairing separately and hence the original mean,
\begin{equation}\label{eq:tracking}
 I_0(R;b_{-Rh})=I_0(0;b).
\end{equation}
At a fixed window let $h\ne0$ and $h_\parallel=h\cdot\om$.
In the kinetic limit,
\begin{equation}\label{eq:directional-parts}
 \lim_{R\to\infty}\Rev^{(R)}=0,\qquad
 \lim_{R\to\infty}\LaD^{(R)}
   =\1_{\{h_\parallel=0\}}\LaD .
\end{equation}
For $h_\parallel=0$ the ladder is unchanged at every slope.
The measured mean and its contrast therefore satisfy
\begin{equation}\label{eq:contrast}
 \boxed{\begin{aligned}
 &\lim_{R\to\infty}\lim_{\eps\downarrow0}
       \bigl(I_\eps(R),\Delta I_\eps(R)\bigr)\\
 &\qquad =
 \begin{cases}
   (\LaD,\Rev),&h_\parallel=0,\\
   (0,\LaD+\Rev),&h_\parallel\ne0 .
 \end{cases}
 \end{aligned}}
\end{equation}
\end{theorem}

For fixed transverse $Rh$, the tilt vanishes as
$\eps |R|\,|h|/|\kv|$ while the shift $-Rh$ in $z$ stays
finite. At double scattering a flight $(t_1,s_1)$ enters
the difference with weight $1-e^{-\ii R t_1 h\cdot s_1}$.
Flights perpendicular to $h$ give zero contrast, and the
difference need not grow monotonically with $R$.
Tracking a longitudinal shift also requires moving the
wave-number window.

For a transverse scan, fix $R$ and $b\ge0$ with both limiting
intensities positive. A predictor using only the common
limiting Stokes radiance history must give both pulses the
same value $P$. The smallest possible worst-case relative
error equals the normalized intensity contrast,
\begin{equation}\label{eq:prediction-contrast}
 \inf_{P\in\R}\max_{j\in\{0,R\}}
 \frac{|P-I_0(j)|}{I_0(j)}
 =\frac{|I_0(0)-I_0(R)|}{I_0(0)+I_0(R)} .
\end{equation}
If both relative errors are at most $\delta$, the triangle
inequality gives $|I_0(0)-I_0(R)|\le\delta[I_0(0)+I_0(R)]$.
The harmonic mean attains equality. The angular factor
$\eps^{-2}$ cancels in the contrast even before the limit.

At finite wavelength transverse subtraction incurs both
residual interference and kinetic approximation errors.
For $\sigma>0$, fixed $h,R,b$ and
$0<\beta<1/138$, Theorem~\ref{conducting-cbs} gives, uniformly
on $[0,T_*]$ for sufficiently small $\eps$,
\begin{equation}\label{eq:contrast-accuracy}
 \begin{aligned}
 \big|\Delta I_\eps(R)-\Rev\big|
   &\le |\Rev^{(R)}|+C_{h,R,b}\eps^\beta,\\
 \big|I_\eps(R;b_{-Rh})-I_\eps(0;b)\big|
   &\le C_{h,R,b}\eps^\beta .
 \end{aligned}
\end{equation}
The first bound assumes $h_\parallel=0$. The tracking bound
holds for every $h$. For families calibrated to the two
preparations, each bound acquires an additional term
proportional to $\Delta_\eps(\mathfrak c_0)+\Delta_\eps(\mathfrak c_R)$
[Eq.~\eqref{eq:calibration-cost}]. These bounds apply to fixed gradients.
The ordered paths alone admit every positive exponent
below $1/4$ [Eq.~\eqref{eq:trial-quarter}]. The smaller
exponent for the physical field reflects the control of
off-band frequencies. The limiting classification also
holds for lossless particles.

The transverse scan also supplies the ladder background
for the classical enhancement factor. After separation,
take $\varphi(0)=1$ and increase $W$. The normalized overlap
tends to one uniformly over separations accessible in time $T$
[Eq.~\eqref{eq:plane-order-error}].

Mishchenko~\cite{Mishchenko1992} related the ladder and
cyclical parts of the polarized backscattering matrix at exact
opposition. For a layer, Doicu and Mishchenko~\cite{DM4}
separate the single-scattering part of the ladder reflection
matrix before relating multiple scattering to the crossed
contribution. As Table~\ref{tab:orders} shows, a single visit
is its own reverse.

For our pulse in the wide-beam limit, select the reciprocal
analyzer $\overline e$. This preserves the axis of linear
polarization or the helicity of circular polarization upon
reversal. At the cone center the endpoint phase is unity.
Interchanging entrance and exit times on the partner path
gives equal ladder and crossed weights at each $n\ge2$.
If $D^\circ>0$ is the ladder density and $D_1^\circ$ its
single-scattering part, the enhancement is
\begin{equation}\label{reciprocal-enhancement}
 \mathcal E_\circ
    =1+\frac{D^\circ-D_1^\circ}{D^\circ}
    =2-\frac{D_1^\circ}{D^\circ}.
\end{equation}
This is the single-scattering correction familiar from the
vertically co-polarized slab formula
\cite[Eq.~(14.5.7)]{MishchenkoTravisLacis2006}.
Here both densities refer to a pulse after a finite travel
time in an unbounded cloud. In the slab they describe
reflection at a boundary.

Corollary~\ref{measured-enhancement} gives the corresponding
ratio of mean readings. The kinetic limit comes first at
fixed $W,R,b$, followed by the transverse scan, the wide-beam
limit and finally the narrowing of the window to the cone center.

\section{Discussion}\label{sec:discussion}

For a reference pulse the contribution of the mean field to
the backward cone decays faster than any power of $\eps$
[Eq.~\eqref{eq:coherent-beam}]. Yet reciprocal paths can
still interfere. The same field fluctuations that carry
diffuse radiance also carry this interference, starting at
Poisson order two. Thus the near absence of a mean backward
field is compatible with a finite peak in the mean intensity
per unit solid angle.

The same path pairings arise under plane-wave illumination
(Appendix~\ref{sec:classical-comparison}). Starting from the
Foldy--Lax equations~\cite{Foldy1945,Lax1951},
Mishchenko~\cite[p.~7133]{Mishchenko2002} lists the mutual
far-field condition, the omission of repeated visits and
the ladder approximation among the steps leading to the VRTE
\cite{Mishchenko2016,wu2023firstprinciples}. Retaining the
maximally crossed diagrams accounts for reciprocal interference
near opposition~\cite[pp.~365--366]{MishchenkoTravisLacis2006}.

In our pulse experiment both classes emerge from Maxwell
propagation. Reversal preserves the dispersion shell at
opposition. Its contribution can remain visible on an angular
scale of order $\eps$ while vanishing in a fixed macroscopic
average.
The extra shell constraint in Fig.~\ref{fig:shells} suppresses
the other orderings up to a growing cutoff. Separate estimates
control repeated visits, overlapping clusters and high orders.
Related problems with repeated encounters arise in quantum
diffusion~\cite{ErdosSalmhoferYau2007a,ErdosSalmhoferYau2008}.

In rigorous transport limits for weak disorder
\cite{ErdosYau2000,LukkarinenSpohn2007} and low density
\cite{EE,Mikkelsen2023}, the choice of observables specifies
which features of the wave survive. Wigner descriptions
retain polarization and can be extended to correlations
between frequencies
\cite{RPK,Fannjiang2007,BorceaGarnier2016,AkianSavin2024}.
Here Stokes radiance retains the relative phase of polarization
components on a ray. The cone also probes phase differences
between separated points of the pulse. A tilt probes the
chord between the first and last scatterers. A longitudinal
gradient also probes the difference in entrance times and
can displace the ladder background.

An experimental test could compare angular scans of light
backscattered by a suspension at two incident wavefront tilts.
A longitudinal scan would also require wave-number resolution.
As in polarized layer reflection~\cite{DM4} and weak localization
in an acoustic slab~\cite{Messaoudi2024}, the boundary introduces
a length scale. Our $T$ is the travel time in an unbounded
cloud. Predicting a time-gated signal requires modeling
propagation to the boundary, transmission and collection.

Wavefront tilts have been used to study correlations of
transmitted patterns~\cite{Yilmaz2021}. In backscattering,
Pink et al.~\cite{Pink2025} measured the background with a
clustered random phase pattern. Here both illuminations remain
coherent. A loss of contrast in a fixed window can result from
a displacement of the interference pattern. Recovering the
original mean by following the shift [Eq.~\eqref{eq:tracking}]
provides a direct test of this explanation.

Translating the pulse changes its spatial radiance but
preserves every cone mean even at finite wavelength, since
the measurement integrates over position in a homogeneous
cloud. Sensitivity to position could reveal a boundary or a
finite collection region.

Using the same cloud or independent clouds with the same law
gives the same mean difference. The sampling variance also
depends on correlations between measurements. A further
problem is to follow the contrast as the angular acceptance
varies between the two resolutions.

The full limiting radiance history determines the flow of
polarized energy yet can leave reciprocal interference
undetermined. For two positive cone intensities the normalized
contrast sets a sharp lower bound on the worst relative error
of any prediction based on that history alone
[Eq.~\eqref{eq:prediction-contrast}]. The resolution of the
measurement thus helps determine which microscopic correlations
a macroscopic theory must retain.

\par\medskip
\section*{Declarations}
This work received no grant funding. The author declares no
conflicts of interest.

OpenAI Codex (GPT 6.3 Astra) assisted with mathematical proof
development in Lean, manuscript preparation, and the \LaTeX{}
drawing code for Figs.~1--6. The author led the research and
verified the theory and text.

\section*{Data Availability}
This theoretical study used no experimental data. For the
Lean proofs, dependency versions, verification instructions
and a table linking the results to their formal statements,
see the Zenodo archive (DOI
\href{https://doi.org/10.5281/zenodo.25684877}{\mbox{10.5281/zenodo.25684877}}).

\onecolumngrid
\appendix
\counterwithin{theorem}{section}
\section{One incident field and two kinds of data}\label{sec:preparation}

The appendices specify the two predictions and outline their
derivation. The full mathematical proofs have been formalized
in Lean~4 with Mathlib~\cite{deMouraUllrich2021,Mathlib2020}.

We use complex fields in $\HH=L^2(\R^3;\C^6)$, with inner
products conjugate linear in the first variable. A star denotes
the Hermitian adjoint and $\trans$ the transpose. The analytic
signal of the deterministic input $u_\eps\in\HH$ is twice its
positive-frequency component. With $s=s(p)$ it is
\begin{equation}\label{eq:signal}
 \widehat v_\eps(p)=
 \begin{pmatrix}P_s&-J(s)\\ J(s)&P_s\end{pmatrix}
 \widehat u_\eps(p).
\end{equation}
For almost every configuration use the finite-energy weak
Maxwell evolution of Eq.~\eqref{eq:physical-evolution}. In
the energy variable the continuous $L^2$ orbit satisfies
$\ii\partial_t\Psi=(N_q\mathsf M_0N_q-\ii\diag((\gamma/q)I_3,0))\Psi$,
where $\mathsf M_0$ is the free Maxwell operator
$(E,H)\mapsto\ii(\nabla\times H,-\nabla\times E)$
on the curl domain.
The initial displacement and magnetic field are divergence free.
The same configuration enters the initial electric field and
the subsequent propagation. In the energy variable the initial
state and physical output are
\begin{equation}\label{eq:physical-field}
 \Psi_\eps(0)=N_qv_\eps,\qquad \phys_\eps(t)=N_q\Psi_\eps(t),
 \qquad N_q=\diag(q^{-1/2}I_3,I_3).
\end{equation}

For a fixed macroscopic detector, the incident data are
specified by testing the Wigner matrix
\begin{equation}\label{eq:wigner}
 W_\eps[U](x,k)=(2\pi)^{-3}\!\int e^{-\ii k\cdot y}
     U(x+\eps y/2)U(x-\eps y/2)^*\dd y .
\end{equation}
For transport, $\widehat u_\eps$ is supported on $\eps p\in
\mathcal K$ and $\sup_{0<\eps\le1}\|u_\eps\|_2<\infty$.
The incoming data are a finite positive matrix measure $\mu$
in electric coordinates on $\mathcal D=\R^3\times\mathcal K$
such that, for every fixed Schwartz analyzer $A$,
\begin{equation}\label{eq:incoming}
 \Weyl_\eps[A](v_\eps)\longrightarrow\mu[A^\flat],\qquad
 A^\flat=B_{s(k)}^*A B_{s(k)},\qquad
 \mu[a]=\int\tr(a\,\dd\mu).
\end{equation}
For the transverse reference pulse in Eq.~\eqref{eq:signal-beam},
removing the carrier leaves a field converging in $L^2$ to
$\varphi B_{\om} e$. Thus
\begin{equation}\label{eq:beam-measure}
 \mu(\dd x,\dd k)=|\varphi(x)|^2ee^*\dd x\,\delta_{\kv}(\dd k).
\end{equation}

For the cone we require only a calibration $\mathfrak c$
of the matrix spectrum $\SpecPower_\eps=\widehat v_\eps\widehat v_\eps^*$.
Take finitely many reference pulses of Eq.~\eqref{eq:signal-beam}
at one interior carrier $\kv$, with spectra $\SpecPower_{\eps,j}$,
$j\in J$. For measurable windows $\CalWindow_\eps$, complex coefficients
$\alpha_{\eps,j}\to\alpha_j$ and errors $\delta_\eps\to0$,
require for all sufficiently small $\eps$ and almost every
$p$ the existence of coefficients satisfying
\begin{equation}\label{eq:calibration}
 \1_{\CalWindow_\eps}(p)\SpecPower_\eps(p)=
 \sum_{j\in J}(\alpha_{\eps,j}+d_{\eps,j}(p))\SpecPower_{\eps,j}(p),
 \qquad |d_{\eps,j}(p)|\le\delta_\eps .
\end{equation}
The equality holds on the entire momentum space. The unmatched
energy must satisfy
\begin{equation}\label{eq:tail}
 E_{\rm out}(\eps)=\int_{\CalWindow_\eps^c}\|\widehat v_\eps(p)\|^2
                  \dd\widehat p=o(\eps^2).
\end{equation}
The coefficients represent a matrix spectrum and need not be
probabilities. The angular magnification explains the scale of
the discarded energy. A reference pulse calibrates itself
exactly, even after multiplication of its Fourier components
by a common momentum-dependent phase.

For a calibrated family the remaining transport information
is spatial.
Write $\xi=p-\kv/\eps$ for the incident momentum offset.
Equation~\eqref{eq:calibration} controls the retained spectrum
and Eq.~\eqref{eq:tail} makes the discarded part vanish in
$L^1$. Since the reference spectra have compact support in
$\xi$, we obtain, with $a_j=B_{\om} e_j$,
\begin{equation}\label{eq:power-profile}
 \SpecPower_\eps(\kv/\eps+\xi)\longrightarrow
 \sum_j\alpha_j|\widehat\varphi_j(\xi)|^2a_ja_j^*
 \quad\text{in }L^1(\dd\widehat \xi).
\end{equation}
Fourier inversion gives uniform convergence of the demodulated
autocorrelation in Eq.~\eqref{eq:spatial-correlation}. What
remains to determine is the spatial diagonal of $K_\eps$.

\begin{theorem}[Spatial criterion under spectral calibration]\label{thm:calibrated-wigner}
Under the band and energy bounds above, a calibrated family
admits incoming data if and only if $K_\eps(x,x)\dd x$ converges
against Schwartz tests to a finite positive $6\times6$ matrix
measure $M$. In that case
\begin{equation}\label{eq:carrier-fiber}
 \lim_{\eps\downarrow0}\Weyl_\eps[A](v_\eps)
 =\int\tr\bigl(A(x,\kv)M(\dd x)\bigr).
\end{equation}
\end{theorem}

On the retained spectrum $p-\kv/\eps$ stays bounded.
Freezing a smooth test at the carrier therefore costs one
power of $\eps$. The discarded field has $L^2$ norm $o(\eps)$
by Eq.~\eqref{eq:tail}, so its mixed terms fit the same bound,
\begin{equation}\label{eq:calibrated-freeze}
 \left|\Weyl_\eps[A](v_\eps)-
 \int\tr\bigl(A(x,\kv)K_\eps(x,x)\bigr)\dd x\right|\le C_A\eps .
\end{equation}
Choosing tests constant in momentum near $\kv$ gives the
converse implication. By Eq.~\eqref{eq:signal} the limiting
electric block $M_E$ is transverse and determines the full
measure,
\begin{equation}\label{eq:field-compression}
 M=B_{\om}M_E B_{\om}^*,\qquad
 \tr M_E=\tfrac12\tr M,\qquad
 \mu(\dd x,\dd k)=M_E(\dd x)\delta_{\kv}(\dd k).
\end{equation}
The error in Eq.~\eqref{eq:calibrated-freeze} concerns the
momentum replacement alone. The spatial measure can converge
at a different rate.

This criterion explains the two operations in
Table~\ref{tab:preparations}. Alternate two translations of a
nonzero localized pulse with different spatial intensities.
They have identical matrix power spectra but different diagonal
limits. Conversely, alternate the two preparations of
Theorem~\ref{thm:separation}. They have identical incoming
measures but different cone limits. For a sufficiently large
fixed phase gradient their nonzero limiting power profiles
have disjoint supports, ruling out
Eq.~\eqref{eq:power-profile}. Recentering at another carrier
would send both profiles to infinity with nonzero mass.

\section{From a particle response to the classical VRTE}\label{sec:vertex}

The extinction and phase matrices in Eq.~\eqref{eq:classical-vrte}
come from a single complex scattering amplitude. Scale the body to unit size and let $U_*(t)$ be the Maxwell
evolution of the isolated inclusion in the energy variable.
For complex frequency $\freq$ with $\Im\freq>0$, put
$q_*=1+c\chi$, $\mathfrak g(\freq)=c\freq+\ii\sigma$ and
$w_{p,j}=\chi e^{\ii p\cdot x}(e_j,0)/\sqrt{q_*}$, with $e_j$
a Cartesian basis vector. Damping a record of duration $\tau$
gives $R_\tau(\freq)=-\ii\int_0^\tau e^{\ii\freq t}U_*(t)\dd t$.
The electric transition matrix is
\begin{equation}\label{eq:record}
 [\TT_\tau(\freq;p,p')]_{ij}
 =\freq\mathfrak g(\freq)\widehat\chi(p-p')\delta_{ij}
   -\freq\mathfrak g(\freq)^2\langle w_{p,i},R_\tau(\freq)w_{p',j}\rangle .
\end{equation}
The second term includes all returns inside the particle.
With $\mathcal T_{\eta,\tau}(\kappa)=\TT_\tau(\kappa+\ii\eta)$,
put $D_\kappa=\lim_{\eta\downarrow0}\mathcal T_{\eta,\infty}(\kappa)$.
The transverse amplitude for incident direction $s'$ is
\begin{equation}\label{eq:amplitude}
 F_\kappa(s,s')=(4\pi)^{-1}P_sD_\kappa(\kappa s,\kappa s').
\end{equation}
This is the body-frame quantity rotated in Eq.~\eqref{eq:rotation}.
Its two transverse components give the amplitude matrix in
the convention of Ref.~\cite[Sec.~3.3]{MishchenkoTravisLacis2006}.

The volume integral formulation~\cite{costabel2010volume}
reduces the real-frequency limit to inversion on the
particle support. In the lossless case outgoing uniqueness
excludes a nonzero homogeneous solution. For a conducting
particle the imaginary part controls the inverse. Damping
controls the discarded part of a finite record but shifts the
frequency off the real axis. Analyticity near the band allows
us to cancel the linear term in that shift using the same record
twice. Let $|\cdot|_N$ take the supremum over both momenta
and their derivatives through any fixed order $N$. Uniformly
in $\kappa\in I$, for sufficiently small $\eta>0$ we have
\begin{equation}\label{eq:record-rate}
 \begin{aligned}
 |\mathcal T_{\eta,\tau}(\kappa)-D_\kappa|_N
   &\le C_N\eta &&\text{if }\eta\tau\ge2\log(1/\eta),\\
 |2\mathcal T_{\eta,\tau}(\kappa)-\mathcal T_{2\eta,\tau}(\kappa)-D_\kappa|_N
   &\le C_N\eta^2 &&\text{if }\eta\tau\ge3\log(1/\eta).
 \end{aligned}
\end{equation}
Thus $\eta=3\log(\tau)/\tau$ gives an error
$O_N((\log\tau/\tau)^2)$ in the extrapolated amplitude.
The recording time is independent of the travel time in the cloud.
One body response serves every orientation and incident
polarization~\cite{Wu2023}. For matrix values the bounds
are uniform in the rotation as well.

The same normalization fixes the energy budget. Subtracting
the adjoint volume equation from the outgoing one separates
the radiated flux from the work done in the particle. For
$e\perp s$ the diagonal of the transverse optical identity gives
\begin{equation}\label{eq:optical-balance}
 \frac{4\pi}{\kappa}\Im\bigl(e^*F_\kappa(s,s)e\bigr)
 =\int_{\Sph}\|F_\kappa(s',s)e\|^2\dd s'
    + e^*\mathcal A_\kappa(s,s)e .
\end{equation}
Here $\mathcal A_\kappa$ is $\sigma$ times the Gram kernel of
the internal electric fields with weight $\chi$. Its matrix
on any finite collection of incident directions and polarizations
is positive semidefinite. At $\sigma=0$ the work term vanishes
for each orientation. Averaging then preserves the exact balance
between extinction and scattering.

To pass from one particle to the cloud, average over the
rotations in Eq.~\eqref{eq:rotation}. For $\kappa=L|k|$, $s=s(k)$, define
\begin{align}
 \Kamp(s)&=\frac{2\pi\ii\rho}{\kappa L}\av{F_{\kappa,g}(s,s)},
 \qquad U_\kappa(s,t)=\exp(t\Kamp(s)),\label{eq:extinction}\\
 (\mathcal G a)(x,k)&=\frac{\rho}{L}\int_{\Sph}
  \av{F_{\kappa,g}(s',s)^* a(x,|k|s') F_{\kappa,g}(s',s)}
  \dd s'.\label{eq:gain}
\end{align}
The solid angle measure has mass $4\pi$. In the adjoint
description the detector is transported along the ray by
$\mathcal U_t a=U_\kappa(s,t)^*a(x+ts,k)U_\kappa(s,t)$.
The mild solution and its collision orders are
\begin{equation}\label{eq:collision-series}
 \begin{gathered}
 f_A^{(0)}(t)=\mathcal U_t A^\flat,\qquad
 f_A^{(n+1)}(t)=\int_0^t\mathcal U_{t-r}\mathcal G f_A^{(n)}(r)\dd r,\\
 f_A(t)=\sum_{n\ge0} f_A^{(n)}(t),\qquad C_n(A,T)=\mu[f_A^{(n)}(T)] .
 \end{gathered}
\end{equation}
Bounded scattering on the band and the ordered time volume
$T^n/n!$ give convergence and uniqueness on finite intervals.

In an orthonormal transverse frame $V_s$ let
$\Scat_{\kappa,g}(s,s')=V_s^*F_{\kappa,g}(s,s')V_{s'}$.
For the electric coherency $\StJ$ use the convention of
Ref.~\cite{wu2023firstprinciples} just below its Eq.~(15),
\[
 \St(\StJ)=
 \left(\StJ_{11}+\StJ_{22},\ \StJ_{11}-\StJ_{22},\
 -\StJ_{12}-\StJ_{21},\ \ii(\StJ_{21}-\StJ_{12})\right)^\trans .
\]
In particular $\tr(a\StJ)=\tfrac12\St(a)^\trans\St(\StJ)$
with complex-linear extension for general tests.

With $\Scat_g=\Scat_{\kappa,g}(s,s')$ and
$H_\kappa^{\rm f}(s)=(2\pi\ii/\kappa)\av{\Scat_{\kappa,g}(s,s)}$,
the two matrices in particle units are
\begin{equation}\label{eq:stokes-matrices}
 \begin{aligned}
 \StZ_\kappa(s,s')\St(\StJ)
   &=\St\bigl(\av{\Scat_g\StJ\Scat_g^*}\bigr),\\
 \StK_\kappa(s)\St(\StJ)
   &=-\St\bigl(H_\kappa^{\rm f}(s)\StJ+\StJ H_\kappa^{\rm f}(s)^*\bigr).
 \end{aligned}
\end{equation}

Returning to physical units gives $n_0\StK=(\rho/L)\StK_\kappa$
and $n_0\StZ=(\rho/L)\StZ_\kappa$. For a collimated beam
only the zeroth order has an angular atom. It evolves with
extinction along $\om$. Applying the gain once to the atom
gives the source of Eq.~\eqref{eq:classical-vrte}, and applying
it to the remaining orders gives the diffuse integral.
Explicitly, with $a_A(x,s)=V_s^*A^\flat(x,|\kv|s)V_s$,
\begin{equation}\label{eq:stokes-reading}
 \mu[f_A(T)]=\tfrac12\int_{\R^3}\!\bigg[
 \St(a_A(x,\om))^\trans\StI_{\rm c}(T,x)+
 \int_{\Sph}\St(a_A(x,s))^\trans\StI_{\rm d}(T,x,s)\dd s\bigg]\dd x .
\end{equation}
This identity specifies the direct and diffuse equations in
weak form. The initial Stokes column on the direct ray is
$|\varphi(x)|^2\St(V_{\om}^*ee^*V_{\om})$ and the diffuse part
is initially zero. With $u_T=V_{\om}^*U_\kappa(\om,T)e$,
the direct solution is
$\StI_{\rm c}(T,x)=|\varphi(x-T\om)|^2\St(u_Tu_T^*)$.

The transport solution also determines energy flux.
For a directional electric coherency $M=P_sMP_s$, the joint
matrix $W=B_sMB_s^*$ satisfies
$W_{HE}=J(s)M=W_{HH}J(s)$. Since $J(s)^2=-P_s$,
\begin{equation}\label{eq:tensor-inverse}
 \mathbf P_s=\tfrac12 W_{HE}=\tfrac12 W_{HH}J(s),\qquad
 M=-2J(s)\mathbf P_s .
\end{equation}
Thus a directionally resolved Poynting--Stokes tensor determines
the full transverse coherency, and hence all four Stokes components.
In the limiting cone this reconstruction holds separately for
each pairing at every order [Eq.~\eqref{eq:path-profile}].

\begin{corollary}[Two measurements of the directional tensor]
\label{physical-tensor}
Use the physical field in Theorem~\ref{recorded-orders}. For a
Schwartz $3\times3$ analyzer $a$ compare the contractions
\[
 \tfrac12\tr(a W_{HE}),\qquad
 \tfrac12\tr(J(s) a W_{HH}).
\]
In the Weyl measurement, $W$ is the Wigner matrix, $a=a(x,k)$,
and $s=s(k)$ on the band. Extend the magnetic analyzer using a
smooth radial cutoff equal to one on the band and zero near $k=0$.
In the cone use the spectral matrix in Eq.~\eqref{eq:cone},
$a=a(z)$ and $s=-\om$. Under the respective incident conditions
the sum over orders of the absolute differences of the two
expected readings tends to zero uniformly on $[0,T_*]$, as does
the difference of their full means.
\end{corollary}

\begin{corollary}[Spatial flux without a momentum filter]
\label{physical-flux}
Under the incoming Wigner hypothesis, let
$a\in C_c^\infty(\R^3;\mat{3})$. Both limits in
Eq.~\eqref{eq:main} hold for the physical field with
\begin{equation}\label{eq:local-flux}
 Q_a(E,H)=\frac12\int_{\R^3}\tr\bigl(a(x)H(x)E(x)^*\bigr)\dd x .
\end{equation}
Use the transport series \eqref{eq:collision-series} with terminal
datum $a(x)J(s(k))/2$ on $\mathcal D$. No cone calibration is
required.
\end{corollary}

For example, the third component of the local Poynting vector
is $\tfrac12\Re(H_2\overline E_1-H_1\overline E_2)$. A
weighted integral of this component is obtained by taking
the real part of Eq.~\eqref{eq:local-flux} with the corresponding
antisymmetric analyzer.

To remove the outgoing momentum cutoff insert a smooth
radial function equal to one on $|k|\le2R$, $LR\ge b_+$.
It leaves the transport prediction unchanged. The magnetic
tail estimate and decay of the spatial test bound the sum
of absolute errors caused by the cutoff by $C/R+c_R\eps$.
Take the kinetic limit before sending $R$ to infinity.

The polarization formulas so far allow any orientation
law. For Haar-distributed rotations, the phase matrix in
scattering-plane frames depends only on frequency and the
scattering angle $\theta=\arccos(s\cdot s')$. At forward and
backward scattering we choose a common plane normal for the two
frames. Reciprocity
leaves at most ten independent entries,
\begin{equation}\label{haar-phase}
 \StZ_\kappa(\theta)=
 \begin{pmatrix}
 a_1& b_1& b_2& b_3\\
 b_1& a_2& b_4& b_5\\
 -b_2&-b_4&a_3& b_6\\
 b_3& b_5&-b_6&a_4
 \end{pmatrix}.
\end{equation}
If the inverted particle is a rotation of the original,
$\chi(-x)=\chi(g_0^{-1}x)$ for some $g_0\in\SO$, then
\begin{align}
 b_2=b_3=b_4=b_5&=0,\label{eq:six-elements}\\
 \StK_\kappa(s)&=K_\kappa I_4 .\label{eq:scalar-extinction}
\end{align}
This additional symmetry separates the $(I,Q)$ and $(U,V)$
blocks, leaving at most six entries and a scalar extinction
independent of direction.

\section{How the two laws emerge from one field}\label{sec:statistics}

To identify the terms of Table~\ref{tab:orders} we follow
one Poisson order through the two measurements.
In particle coordinates the Poisson intensity is
$\lambda_\eps\,\dd y\,\marklaw(\dd g)$ with $\lambda_\eps=\rho\eps$.
The $n$th compensated integral centers the dependence on each
of $n$ distinct sites. Its isometry has two consequences.
Different orders are orthogonal. Within an order, a quadratic
reading of an ordered kernel pairs it with every permutation
of the same sites, with the same rotation at each shared site.
This is the origin of the $n!$ possible pairings.

The Maxwell solution is measurable with respect to the cloud.
Indeed, its dependence on the material coefficients is
measurable and uniqueness fixes the field once the sites and
incident pulse have been specified. Completeness of the Poisson expansion
on this subspace gives the identity
\begin{equation}\label{eq:field-sum}
 \E Q_\eps(\phys_\eps(t))=\sum_{n\ge0}
        \E Q_\eps(\Pi_{\eps,n}\phys_\eps(t)).
\end{equation}
It holds also when the probability space carries extra random
variables. Thus absolute convergence of the order errors
controls the error in the full mean.

To follow one component, include the mean response of a new
particle in the propagation between visits. Compensation then
subtracts that same mean at each insertion. In particle units
let $G_\Sigma$ be the electric resolvent in the background
$\Sigma$ at frequency $\freq=\kappa+\ii\eta$, $\kappa,\eta>0$.
For the site potential $V_{y,g}$ and its transition operator
$\mathcal T_{y,g}$ the self-consistency equations are
\begin{equation}\label{eq:passive}
 \mathcal T_{y,g}=V_{y,g}+V_{y,g}G_\Sigma\mathcal T_{y,g},
 \qquad
 \Sigma=\lambda_\eps\int\mathcal T_{y,g}\dd y\,\marklaw(\dd g)
 \quad\text{in the weak operator sense}.
\end{equation}
For every finite intensity this system has a unique bounded
passive background. Iteration from the vacuum converges in
operator norm at a geometric rate for each fixed $\eta>0$.
The estimate uses the sum of the damping loss and the work
absorbed by the medium to control successive differences.
The contraction factor can approach one as $\eta\downarrow0$.
Uniqueness makes the background translation invariant. On the
kinetic scale the forward response gives $U_\kappa$ in
Eq.~\eqref{eq:extinction}.

Returns to a group of nearby particles are estimated with
the resolvent of their summed profile. This treats overlapping
particles together. The local inverse bound is uniform on
compact sets of relative positions and rotations. Groups
escaping from one another decouple by decay of the free kernel.
These estimates justify the comparison with ordered chains
without imposing a minimum separation.

One can quantify the field approximation before specifying a
detector. Let $N_p=\min\{n:n!\ge\eps^{-p}\}$ for $p>0$.
Take any input with scaled frequencies in a fixed positive band
strictly inside the recording interval. There is a finite expansion
in compensated waves $V_{\eps,n}$ on the same cloud. For
$t<L\eps^{4/5}$ we keep only the vacuum wave at order zero.
Thereafter we symmetrize chains of $n$ distinct marked sites,
invert in frequency and recover the magnetic component from
the curl equation. For $N=N_{1/2}$ the inversion height is
$s_0(N+1)\eps$ with $s_0$ sufficiently large. For each $\beta$
in the range below, the approximating waves use a magnetic cutoff
at wave number $\eps^{-1-\beta}$ in laboratory units.
The unfiltered physical field satisfies
\begin{equation}\label{eq:field-power}
 \sup_{0\le t\le T_*}
 \left(\E\left\|\phys_\eps(t)-\sum_{n=0}^N V_{\eps,n}(t)\right\|_2^2\right)^{1/2}
 \le e_\eps\|v_\eps\|_2,\qquad e_\eps=C\eps^\beta ,
 \quad
 \begin{cases}
  0<\beta<1/16 & (\sigma\ge0),\\
  0<\beta<1/8  & (\sigma>0).
 \end{cases}
\end{equation}
Neither incident limit is needed here. For a quadratic detector
with operator $\mathsf A_\eps$, orthogonality and Cauchy--Schwarz bound
both the sum of absolute order errors and the full mean error
by $\|\mathsf A_\eps\|e_\eps(2+e_\eps)\|v_\eps\|_2^2$, setting the
approximating readings to zero above $N$. This compares waves
at the same wavelength. The cone magnification $\eps^{-2}$
requires a separate estimate in the detector window.

The combinatorial step in the selection argument can be
seen by following a cut through Fig.~\ref{fig:shells}(d).
For a partner permutation $\varpi$, cut the path after
$\cutindex$ visits. Write $a_i=\1_{\{\varpi^{-1}(i)\le\cutindex\}}$.
Matching the momentum transfers as in Sec.~\ref{sec:selection} gives
\begin{equation}\label{eq:cut}
 p'_{\cutindex}=p_0+\sum_{i=1}^n a_i(p_i-p_{i-1})
 =(1-a_1)p_0+\sum_{j=1}^{n-1}(a_j-a_{j+1})p_j+a_n p_n .
\end{equation}
At a local extremum of the visit positions, a suitable cut gives
adjacent coefficients of opposite sign (Fig.~\ref{fig:shells}).
The two shells for one momentum $p$ are then displaced by a
vector $d$ that varies with the neighboring momentum. With
$r=|p|$ and $r'=|p+d|$, azimuthal integration gives the volume
element $2\pi rr'\,\dd r\,\dd r'/|d|$. Integration over the
neighboring momentum makes this singularity integrable.
In fact, for radii bounded below by $a>0$, every excluded
permutation has an interior momentum $p'_j$ such that
\begin{equation}\label{eq:shell-mass}
 \frac{\operatorname{meas}\{\boldsymbol s\in\Omega_{\rm ang}:
       |\,|p'_j|^2-u\,|\le\delta\}}
      {\operatorname{meas}(\Omega_{\rm ang})}
 \le \frac{\delta}{2a^2},\qquad u\in\R,\quad\delta\ge0 .
\end{equation}
Here $\Omega_{\rm ang}$ is the space of free directions with
product solid angle measure. With a free exit the
excluded permutations are all except the identity. With both
endpoints fixed they are all except the identity and reversal.
At $\delta=0$ this proves the angular selection in
Sec.~\ref{sec:selection}. Integrating the bound over level sets
of $w^2/(w^2+x^2)$ for $x=|p'_j|^2-u$ bounds its angular
average by $\pi w/(4a^2)$ for $w>0$.

For the cone comparison we use a lower inversion line,
$\eta=c_0\eps$ with $c_0$ fixed above the compensation threshold.
For bounded incident energy and a fixed matrix test $b$, let
$E_n(t)$ be the sum of the absolute cone readings of all
nonprincipal permutations at order $n\ge1$ of the ordered
approximation. Uniformly on $[0,T_*]$,
\begin{equation}\label{eq:marked-selection}
 E_n(t)\le C_b\,n!D^{n-1}\sqrt\eta\,(1+|\log\eta|)^3 .
\end{equation}
Since $N_p!< N_p\eps^{-p}$ and $N_p=o(\log(1/\eps))$,
the factorial costs at most $p$ powers of inverse wavelength
up to an arbitrarily small loss. Thus
\begin{equation}\label{eq:selection-power}
 \sup_{0\le t\le T_*}\sum_{n=1}^{N_p}E_n(t)
   \le C_{b,\beta,p}\eps^\beta,\qquad
 0<p<1/2,\quad 0<\beta<1/2-p .
\end{equation}
The high orders of the Maxwell field are controlled separately
[Eqs.~\eqref{eq:marked-tail} and \eqref{eq:cone-start}].

The surviving pairs share a two-frequency transport recursion.
To see this before taking the limit, write $M(p_0,\ldots,p_n)$
for the electric transfer matrix of an ordered chain, including
the end propagators. On the inversion lines used here, reciprocity
takes the self-consistency equation into itself with the same
mark law. Uniqueness gives $\Sigma(p)^\trans=\Sigma(-p)$ for
its Fourier symbol, even for an anisotropic distribution of
orientations. Transpose the partner chain with the visits and
momentum transfers reversed. Equation~\eqref{eq:reflection} gives
\begin{equation}\label{eq:reverse-chain}
 M_{\rm rev}=M(p_0+\xi_*,\ldots,p_n+\xi_*)^\trans,
 \qquad \xi_*=-(p_0+p_n).
\end{equation}
The incident vector is still evaluated at $p_0$. Only the
matrix chain is shifted. The transpose preserves the complex
frequency and the conductivity.

Let $M_1,M_2$ denote the forward matrices at the two frequencies,
with the shift included in $M_2$ for reversal. A direct pair
propagates $f_1 f_2^*$ to $M_1 f_1 f_2^* M_2^*$ at zero shift. To obtain a
reversed pair use the same propagation on three source matrices
and contract at the exit,
\begin{equation}\label{eq:reverse-dyad}
 (M_1 f_1)_i\overline{(M_2^\trans f_2)_j}
 =\sum_{k=1}^3 (M_1 f_1 e_j^\trans M_2^*)_{ik}\,\overline{(f_2)_k}.
\end{equation}
Here $f_1,f_2$ are incident vectors and $e_j$ is a Cartesian basis
vector. Together these identities give the principal pairings of the
ordered approximation at finite wavelength, with a single
wavelength threshold for all positive orders. At order one
there is only the direct term. For a fixed
Weyl test only the direct pairing survives angular integration.
Its gain is Eq.~\eqref{eq:gain}, and inversion in the frequency
difference gives the ordered flights in Eq.~\eqref{eq:collision-series}.

The cone detector retains a second contribution.
For an incoming offset $\xi$ and a detected offset $z$, the
momenta of Sec.~\ref{sec:selection} in particle units satisfy
$p_0=L\kv+\ell\xi$ and $p_n=-L\kv+\ell z$. In
Eq.~\eqref{eq:reflection} the displacement $p_0+p_n=\ell(\xi+z)$
therefore preserves the shell to leading order. Its phase
over a macroscopic flight remains finite. Fourier inversion
matches the internal flight times, leaving the two entrance
times free. Set $\kappa=L|\kv|$ and suppress $\kappa$ in $F$
and $U$.

A path with $n\geq1$ scattering events has $m=n-1$ internal flights
$\pi=((t_j,s_j))_{j=1}^m$ with $t_j\geq0$ and $s_j\in\Sph$. Write
\[
 \begin{gathered}
 |\pi|=\sum_{j=1}^m t_j,\qquad
 d_\pi=\sum_{j=1}^m t_js_j,\\
 T_\pi=T-|\pi|,\qquad
 \dd\pi=\prod_{j=1}^m\dd t_j\dd s_j .
 \end{gathered}
\]
Take $s_0=\om$, $s_{m+1}=-\om$. Attach independent rotations
$\boldsymbol g=(g_1,\ldots,g_n)$ to the $n$ particles and set
$F_j=F_{g_j}(s_j,s_{j-1})$. For $|\pi|\le T$ and
$0\le u\le T_\pi$ the amplitude for this choice of rotations is
\begin{equation}\label{eq:chain}
 A_\pi(u)=U(-\om,T_\pi-u)F_n
    \left[\prod_{j=m}^{1}U(s_j,t_j)F_j\right]U(\om,u).
\end{equation}

Here $T_\pi$ is the macroscopic time left for the entrance
and exit flights. The product runs from $m$ down to $1$
and equals the identity for $m=0$. For a partner with entrance time $v$ the separation
$r_\pi$ of the two entrance points and the outgoing polarization
$w_\pi$ are
\begin{equation}\label{eq:pairings}
 \begin{array}{c|cc}
  &r_\pi(u,v)&w_\pi(v)\\ \hline
  \text{ladder}&(u-v)\om&A_\pi(v)e\\[2pt]
  \text{reversed}&d_\pi+(u-v)\om&
          P_{\om}A_\pi(T_\pi-v)^\trans e .
 \end{array}
\end{equation}

Reciprocity transposes the amplitude and exchanges entrance and
exit. The product is averaged over a single list of rotations
with law $\marklaw^{\otimes n}$. For either row $\alpha$ the
matrix density is
\begin{equation}\label{eq:path-profile}
 \begin{split}
 D_n^\alpha(z)
   ={}&\frac{(\rho/L)^n}{2\pi|\kv|^2}
       \int_{|\pi|\leq T}\int_{[0,T_\pi]^2}
       e^{-\ii z\cdot r_\pi(u,v)}\\
   &\quad{}\times\Gamma_\varphi(r_\pi(u,v))\,
       \av{(A_\pi(u)e)\,w_\pi(v)^*}_n\dd u\dd v\dd\pi .
 \end{split}
\end{equation}

Write $b_-(z)=B_{-\om}^*b(z)B_{-\om}$. Set
\begin{align*}
 \Lorder{n}[b]&=\int_{\R^3}\tr\bigl(b_-(z)D_n^{\mathrm{ladder}}(z)\bigr)\dd z
       && (n\geq1),\\
 \Corder{n}[b]&=\int_{\R^3}\tr\bigl(b_-(z)D_n^{\mathrm{reversed}}(z)\bigr)\dd z
       && (n\geq2).
\end{align*}

Set $\Lorder{0}=\Corder{0}=\Corder{1}=0$. With the coefficients
of Appendix~\ref{sec:preparation} the cone prediction is
\begin{equation}\label{eq:calibrated-target}
 B_n(\mathfrak c,b,T)=\sum_j\alpha_j
    \bigl(\Lorder{n,j}[b]+\Corder{n,j}[b]\bigr).
\end{equation}
The internal time simplex supplies $T^{n-1}/(n-1)!$ and
the two endpoint times contribute at most $T^2$. Bounded
amplitudes and $|\Gamma_\varphi|\le\|\varphi\|_2^2$ give
\begin{equation}\label{eq:path-majorant}
 \sup_z\|D_n^\alpha(z)\|\le C_{T_*}\, C_{\rm sc}^n
        T^2\,\frac{T^{n-1}}{(n-1)!},\qquad 0\le T\le T_*.
\end{equation}
The same bound holds when the norm is taken inside the
integrals over flights, endpoint times and rotations in
Eq.~\eqref{eq:path-profile}, uniformly in $z$. Integration
over $z$ uses the decay of the detector test $b$. Thus the
tested series converge absolutely at every fixed finite
optical depth.

It remains to compare these paths with the measured field.
An estimate on total field energy alone would lose the factor
$\eps^{-2}$ in the cone. The comparison is made in a positive
detector dominating the chosen matrix test. Localizing the
last receiving particle first controls the exterior contribution.
On the remaining bounded region one controls the high orders of
the Maxwell field. For the energy-state cone readings
$a_{\eps,n}(t)$ of a reference beam the two decisive bounds are
\begin{align}
 \lim_{N\to\infty}\limsup_{\eps\downarrow0}
  \sup_{\tau\le t\le T_*}\sum_{n\ge N}|a_{\eps,n}(t)|&=0
   \qquad(\tau>0),\label{eq:marked-tail}\\
 \sum_{n\ge0}|a_{\eps,n}(t_\eps)|&\longrightarrow0
   \qquad(t_\eps\ge0,\ t_\eps\to0).\label{eq:cone-start}
\end{align}
For $t_\eps\to t>0$, removal of the common carrier phase
allows the fixed-order comparison at moving times. At the
initial endpoint finite propagation controls the random
electric lift on the shortest intervals. For the remaining
times approaching zero one compares the localized response
with its causal continuation before preparation. The prediction
also vanishes by Eq.~\eqref{eq:path-majorant}. Compactness of
$[0,T_*]$ now turns the sequential limits into uniform ones.
For extremely high orders a separate estimate already holds
before any assumption on the incident limit. For sufficiently
large fixed $D$ and small $\eps$ the energy state satisfies
\begin{equation}\label{eq:energy-tail}
 \sup_{0\le t\le T_*}\sum_{n\ge\lceil D/\sqrt\eps\rceil}
    \E\|\Pi_{\eps,n}\Psi_\eps(t)\|_2^2
 \le \exp\!\left(-\frac{\log 2}{2\sqrt\eps}\right)\|v_\eps\|_2^2 .
\end{equation}
This follows by bounding the factorial moments of the order
energies through order $\lfloor1/\sqrt\eps\rfloor$. The exponential
absorbs the cone magnification. The tightness argument above
also covers the orders between a fixed cutoff and this scale.

The first few optical periods admit a stronger estimate.
Use Eq.~\eqref{eq:signal-beam} with the band projection retained.
Here the Schwartz envelope may have noncompact spectrum. Write
$q_{\eps,n}(t)$ for the cone orders of either $\phys_\eps$ or
$\Psi_\eps$ and $Y_n(t)=\Lorder{n}[b; t]+\Corder{n}[b;t]$.
For fixed $H_0\ge0$, $0<\gamma_0\le2$ and
$0\le t\le H_0\eps^{(3+\gamma_0)/5}$,
\begin{equation}\label{eq:early-price}
 \sum_{n\ge0}|q_{\eps,n}(t)|
 +\sum_{n\ge0}|q_{\eps,n}(t)-Y_n(t)|
 \le C\eps^{\gamma_0}.
\end{equation}
The incident spectrum controls order zero. Finite propagation
confines the effect of an added particle to a ball of radius
$O(\eps+t)$. The first Poisson moment bounds the positive orders
together by $C(\eps+t)^5/\eps^3$. The path prediction costs
$O(t^2)$ by Eq.~\eqref{eq:path-majorant}. Both bounds fit the
stated interval, including at zero conductivity.

Remove the electric weight on each configuration before taking
the Poisson projections. For a nonnegative scalar Schwartz
majorant $g\ge\|b\|_{\rm op}$ and a square-integrable field
$V$ determined by the cloud, Eq.~\eqref{eq:field-sum} gives
\[
 p_V=\sum_{n\ge0}\E\Cone_\eps[\kv,gI_6](\Pi_{\eps,n}V)
     =\E\Cone_\eps[\kv,gI_6](V).
\]
This identity allows us to apply the correction to the full
field in each realization before averaging. For $X=\Psi_\eps(t)$ and $Z=X-\phys_\eps(t)$
the localized comparison gives
\begin{equation}\label{eq:physical-defect}
 \sup_{0\le t\le T_*}p_Z=o(1),\qquad
 \sup_{0\le t\le T_*}p_X=O(1).
\end{equation}
The first estimate uses the adjoint response at the receiving
particle, since the propagated wave and the random weight are
correlated. Cauchy--Schwarz bounds the sum of absolute changes
in the readings by $2\sqrt{p_X p_Z}+p_Z$. For a fixed Weyl
test the analogous comparison uses the ordinary field norm.

The last step extends the comparison from reference beams
to calibrated families.
Joint translation of the incident field and the cloud leaves
the cone reading invariant. The operator representing each
ensemble-averaged order therefore commutes with translations
and acts in Fourier space by a matrix multiplier. For either
output and fixed $b,t$ we display the dependence on $v_\eps$ as
\begin{equation}\label{eq:phase-blind}
 q_{\eps,n}^{\Cone}(t;v_\eps)=
 \int\tr\bigl(M_{\eps,n}(p)\SpecPower_\eps(p)\bigr)\dd\widehat p .
\end{equation}
Disjoint momentum regions thus contribute additively. A momentum-dependent phase common
to all components cancels.

For order zero this symmetry gives much more. The averaged
linear propagator commutes with translations and is a contraction,
also when the electric weight is removed before averaging.
Its Fourier multiplier cannot increase the incident power at
any mode, up to a null set. To see the uniformity in resolution,
let $b^{(\lambda)}(z)=\lambda^{-2}b(z_\parallel\om+z_\perp/\lambda)$
dilate the transverse window only. Denote by $q_{\eps,0}(t;b^{(\lambda)})$
the corresponding order of the physical field. For any integer
$m\ge1$ the bounds are
\begin{align}
 \sup_{t\ge0,\,\lambda\ge1}\lambda^2|q_{\eps,0}(t;b^{(\lambda)})|
 &\le C_{b,m}\eps^m
 &&\text{for a beam},\label{eq:coherent-beam}\\
 \sup_{t\ge0,\,\lambda\ge1}\lambda^2|q_{\eps,0}(t;b^{(\lambda)})|
 &\le C_b E_{\rm out}(\eps)/\eps^2+C_{b,m}\eps^m
 &&\text{for a calibrated family}.\label{eq:coherent-calibrated}
\end{align}
The forward and backward carriers remain separated in the
longitudinal coordinate, whatever the transverse radius.
Schwartz decay gives the first bound for Eq.~\eqref{eq:signal-beam}
even without compact Fourier support. The second holds for sufficiently small
wavelengths and charges the unmatched energy separately.
The uniformity in all times and radii here concerns the
mean field alone.

For the full order sum the discarded region costs at most
$(\sup_z\|b(z)\|_{\rm op})\,E_{\rm out}(\eps)/\eps^2$.
The coefficient errors multiply bounded reference readings
in a positive detector.
Equations~\eqref{eq:calibration} and \eqref{eq:tail} therefore
transfer the beam limit to the calibrated family. Combining
the order limits with Eq.~\eqref{eq:field-sum} gives both
assertions of Theorem~\ref{recorded-orders}.

\section{From the reversed weight to a measurement}\label{sec:measurement-proof}

There are two sources of oscillation in Eq.~\eqref{eq:path-profile}.
First, for fixed internal flights the detector phase is
$e^{-\ii z\cdot d_\alpha} e^{-\ii(z\cdot\om)(u-v)}$, with
$d_{\rm L}=0$ and $d_{\rm C}=d_\pi$. The first factor has unit
modulus. The integral over $[0,T_\pi]^2$ is the Fourier transform
of an integrable matrix amplitude at frequencies $\pm z\cdot\om$.
By the Riemann--Lebesgue lemma it tends to zero as
$|z\cdot\om|\to\infty$, uniformly in the transverse offset.
For a phase ramp $e^{\ii\mathbf a\cdot x}$ replace $z$ by $z+\mathbf a$.
Equation~\eqref{eq:path-majorant} permits integration over
flights and the fixed detector, and summation over orders.
Thus even if the transverse component of $\mathbf a$ varies arbitrarily,
\begin{equation}\label{eq:axial-escape}
 (\LaD^{(\mathbf a)}[b;T],\Rev^{(\mathbf a)}[b;T])\longrightarrow(0,0)
 \qquad (|\mathbf a\cdot\om|\to\infty).
\end{equation}
Second, every reversed path has an internal flight. Set
$\mathbf a=Rh$ with $h\ne0$ fixed. Hold the flight direction $s_1$,
the other flights and both entrance times fixed. The integral
in the flight duration $t_1$ includes the
time constraint in its amplitude and oscillates at frequency
$R h\cdot s_1$. This frequency diverges in modulus for almost
every $s_1$. The same argument gives, even for transverse $h$,
\begin{equation}\label{eq:tangent-limit}
 \Rev^{(R)}[b;T]\longrightarrow0\qquad(R\to\infty).
\end{equation}
For $h\perp\om$ the ladder phase is unchanged. Each fixed ramp
preserves the incoming Wigner measure and compact spectral
support. Applying Theorem~\ref{recorded-orders} before increasing
$R$ gives Theorem~\ref{thm:contrast}.

For a visible channel in Theorem~\ref{thm:separation}, take
$e=e_1\perp\om$ and analyze the same linear polarization.
Write $D^{\rm rev}=\sum_{n\ge2}D_n^{\rm reversed}$.

\begin{proposition}[Visibility in a reciprocal channel]\label{prop:visibility}
For aligned particles ($\marklaw=\delta_{I_3}$) fix
$\chi,L,\kv$ and put $\kappa=L|\kv|$. In the material set
$\mathcal P_\kappa=\{c\kappa^2+\ii\sigma\kappa:c>0,\ \sigma\ge0\}
\cup\{0\}$ there is a locally finite exceptional set disjoint
from a neighborhood of zero. For each nonzero reference
envelope there exists $T_0>0$ such that, for physical parameters
outside the exceptional set, $0<T\le T_0$ and sufficiently
small positive density depending on these choices,
$\Re\, e_1^* D^{\rm rev}(0)e_1>0$.
A nonnegative reciprocal window then gives a strictly positive
reversed contribution in real part and a strictly positive
limiting mean. The actual mean is positive for all sufficiently
small $\eps$.
\end{proposition}

At double scattering the leading term in density contains the
squared modulus of
$e_1^\trans F_\kappa(-\om,s_1)F_\kappa(s_1,\om)e_1$.
The amplitude depends analytically on $\zeta=c\kappa^2+\ii\sigma\kappa$.
Its coefficient at order $\zeta^2$ is proportional to
$(1-(e_1\cdot s_1)^2)\widehat\chi(\kappa(-\om-s_1))
\widehat\chi(\kappa(s_1-\om))$. The Fourier factors are real
analytic in direction. They equal $\int\chi>0$ at $s_1=-\om$
and $s_1=\om$, respectively. Fixing a direction with nonzero
product leaves only isolated exceptional material parameters.
For short times the overlap has positive real part. Higher
orders are smaller at sufficiently small density, and
continuity gives a finite window with positive contrast.

To approach uniform illumination, use $\varphi_{W,0}(x)=\varphi(x/W)$ with $\varphi(0)=1$,
$W\ge1$ and $M_W=\|\varphi_{W,0}\|_2^2=W^3\|\varphi\|_2^2$.
The normalized autocorrelation in Eq.~\eqref{eq:path-profile}
is $\Gamma_\varphi(r/W)/\Gamma_\varphi(0)$.
It tends uniformly to one since
$|r|\le |d_\pi|+|u-v|\le|\pi|+T_\pi=T$.
For either pairing let
$D_n^{\alpha,\mathrm{pw}}$ denote the density with unit
overlap. Write $B_{n,W}$ and $B_n^{\rm pw}$ for the
corresponding tested sums of both pairings for the finite
pulse and unit overlap, counting order one only once.
With $\phys_{\eps,W}$ the physical field of $\varphi_{W,0}$,
the wide-beam limit and the finite-width error are
\begin{equation}\label{plane-wave}
 \begin{aligned}
 \lim_{W\to\infty}\lim_{\eps\downarrow0}
 \E\Weyl_\eps[A](\phys_{\eps,W}(T))&=\int e^* f_A(T,x,\kv)e\,\dd x,\\
 \lim_{W\to\infty}\lim_{\eps\downarrow0}
 \frac{\E\Cone_\eps[\kv,b](\phys_{\eps,W}(T))}{M_W}
    &=\sum_{n\ge1}B_n^{\rm pw}.
 \end{aligned}
\end{equation}
At fixed $T,b$ we have, for each pairing and for their sum,
\begin{equation}\label{eq:plane-order-error}
 \sum_{n\ge1}\left|\frac{B_{n,W}}{M_W}-B_n^{\rm pw}\right|
 \le C\left(\frac{T}{W}\right)^p ,
\end{equation}
with $p=1$ in general and $p=2$ for a real envelope,
whose autocorrelation is even. For a fixed transport test,
$|\varphi(x/W)|^2\to1$ in the integral of Eq.~\eqref{eq:preview}.
The travel time stays fixed.

At $z=0$ set $D_n^\circ=e^\trans D_n^{\mathrm{ladder},\mathrm{pw}}(0)
\overline e$ and $D^\circ=\sum_{n\ge1}D_n^\circ$. With
unit overlap the $u,v$ integrations separate. Substituting
$v\mapsto T_\pi-v$ in the reversed amplitude and using
$e^\trans P_{\om} A^\trans e=e^\trans A e$ gives the same
weight for the two pairings at every $n\ge2$,
\begin{equation}\label{eq:reciprocal-weight}
 D_n^\circ=\frac{(\rho/L)^n}{2\pi|\kv|^2}
 \int_{|\pi|\le T}
 \av{\left|\int_0^{T_\pi}e^\trans A_\pi(u)e\,\dd u\right|^2}_n\dd\pi .
\end{equation}

The sampling point may approach the center as the pulse
widens. Write $D_{n,W}^\alpha$ for the matrix density
of the widened pulse and $\mathcal N_\alpha$ for the allowed
orders ($n\ge1$ for the ladder, $n\ge2$ for reversal).
For every $z_W\to0$ and either pairing,
\begin{equation}\label{eq:wide-center}
 \lim_{W\to\infty}\sum_{n\in\mathcal N_\alpha}
 \left|\frac{e^\trans D_{n,W}^\alpha(z_W)\overline e}{M_W}
              -D_n^\circ\right|=0 .
\end{equation}
Indeed, the normalized overlap tends uniformly to one for
$|r|\le T$, and $e^{-\ii z_W\cdot r}$ does likewise. The
factorial bound in Eq.~\eqref{eq:path-majorant} permits summation.
This statement concerns densities after the kinetic limit.

For a nonnegative Schwartz window $w$ of integral one, use
$b_r(z)=r^{-3}w(z/r)\diag(\overline e\,e^\trans,0)$.
Here $r>0$ sets the window width in the resolved coordinate.
As $r\downarrow0$, the window samples the center, where the
ladder density is $D^\circ$ and the crossed density is
$D^\circ-D_1^\circ$.

\begin{corollary}[Measured reciprocal enhancement]\label{measured-enhancement}
Fix $T\ge0$ and $0\ne h\perp\kv$. For the reciprocal window
$b_r$, write $\mathcal I$ and $\mathcal I_R$ for the physical
mean readings of $\varphi_{W,0}$ and $\varphi_{W,R}$.
For any of the independent orientation laws,
\begin{equation}\label{eq:measured-parts}
 \lim_{r\downarrow0}\lim_{W\to\infty}\lim_{R\to\infty}\lim_{\eps\downarrow0}\,\frac{1}{M_W}
 \begin{pmatrix} \mathcal I_R\\ \mathcal I-\mathcal I_R\end{pmatrix}
 =\begin{pmatrix}D^\circ\\ D^\circ-D_1^\circ\end{pmatrix}.
\end{equation}

If $D^\circ>0$ the denominator is eventually positive in the
successive limits and
\begin{equation}\label{eq:measured-ratio}
 \boxed{\displaystyle
 \lim_{r\downarrow0}\lim_{W\to\infty}\lim_{R\to\infty}\lim_{\eps\downarrow0}\,\frac{\mathcal I}{\mathcal I_R}
 =2-\frac{D_1^\circ}{D^\circ}\in[1,2].}
\end{equation}

\end{corollary}

At fixed $W,R,r$ the tilt and angular width scale as
$\eps |R|\,|h|/|\kv|$ and $\eps r/|\kv|$. The outer limits
isolate the background, widen the illumination and then
select the center. No interchange of limits
is required.

\section{Accuracy of a fixed backward measurement}\label{sec:rate-proof}

For $V=\phys_\eps$ or $\Psi_\eps$, let $\mathfrak E_\eps(V,b)$
be the larger of the two uniform cone errors in
Eq.~\eqref{eq:main}. The cost of the calibration in Appendix~\ref{sec:preparation} is
\begin{equation}\label{eq:calibration-cost}
 \Delta_\eps(\mathfrak c)
   =\frac{E_{\rm out}(\eps)}{\eps^2}
       +|\delta_\eps|+\sum_{j\in J}|\alpha_{\eps,j}-\alpha_j|.
\end{equation}

\begin{theorem}[Finite-wavelength accuracy of the backward signal]
\label{conducting-cbs}
Assume the cone hypothesis of Theorem~\ref{recorded-orders}
and $\sigma>0$, with any orientation law. For any fixed matrix
test $b$, $T_*>0$ and all sufficiently small $\eps>0$,
\begin{align}
 \mathfrak E_\eps(\phys,b)&\le C_b
      \bigl(\eps^\beta+\Delta_\eps(\mathfrak c)\bigr),
      &0<\beta&<1/138,\label{eq:physical-calibrated}\\
 \mathfrak E_\eps(\Psi,b)&\le C_b
      \bigl(\eps^\beta+\Delta_\eps(\mathfrak c)\bigr),
      &0<\beta&<1/75.\label{eq:energy-calibrated}
\end{align}
\end{theorem}

No incoming Wigner limit is required. Constants and thresholds
may depend on the experiment, calibration, test, time horizon
and exponent. Reference pulses have $\Delta_\eps=0$.
By Eq.~\eqref{eq:phase-blind} calibration errors enter linearly.
A cost $O(\eps^\beta)$ preserves the rate, while qualitative
calibration allows arbitrarily slow convergence.

First compare the ordered paths with the kinetic prediction.
Equations~\eqref{eq:principal-quarter} and \eqref{eq:trial-quarter}
also hold for $\sigma=0$ and for any Schwartz envelope with
the band projection in Eq.~\eqref{eq:signal-beam}. Use height
$c_0\eps$ and any diverging auxiliary magnetic bandwidth.
Let $P_n^\eps$ be the sum of distinct principal pairings and
$Y_n=\Lorder{n}[b]+\Corder{n}[b]$. With one wavelength
threshold for all orders,
\begin{equation}\label{eq:principal-quarter}
 \sup_{0\le t\le T_*}|P^\eps_{n+1}(t)-Y_{n+1}(t)|
 \le CM^n\eps^{1/4},\qquad n\ge0 .
\end{equation}
A radial half-width $R_{\rm rad}=\eps^{-1/4}$ balances the
interior error $O(R_{\rm rad}\sqrt\eps)$ and the tail
$O(R_{\rm rad}^{-1})$. At $N_p$ the exponents for the prediction
tail and the nonprincipal pairings can be chosen below $p$ and $1/2-p$,
respectively [Eqs.~\eqref{eq:path-majorant} and \eqref{eq:selection-power}].
Take $N=N_{1/4}$. Summing all trial permutations for $1\le n\le N$
and setting the other orders to zero gives readings $V_n^\eps$
satisfying
\begin{equation}\label{eq:trial-quarter}
 \sup_{0\le t\le T_*}\sum_n|V_n^\eps(t)-Y_n(t)|
       \le C_{\beta,b}\eps^\beta,\qquad 0<\beta<1/4.
\end{equation}

Now take a compact-spectrum reference pulse and $\sigma>0$.
In comparing the energy state with the ordered paths, moving
the frequency contour controls returns. Restoring it costs
$O(\eps N N!)$ in squared norm after magnification. The main
loss comes from the induced current far from the incident band.
Fourth-power tail decay gives squared error $O(\eps^\alpha)$
for $0<\alpha<2/75$.

Removing the electric weight before projection gives the
correction $Z=\Psi_\eps-\phys_\eps$ on the same cloud.
Its off-band tail decays quadratically. Writing $q_{\eps,n}(V;b,t)$
for a cone order of $V$, we obtain
\begin{equation}\label{eq:defect-power}
 \sup_{0\le t\le T_*}\sum_n |q_{\eps,n}(Z;b,t)|
 \le C_{b,\alpha}\eps^\alpha,\qquad 0<\alpha<1/69 .
\end{equation}
The difference of readings includes a mixed term. Cauchy--Schwarz
with the majorant of Eq.~\eqref{eq:physical-defect} gives
\begin{equation}\label{eq:mixed-power}
 \sup_{0\le t\le T_*}\sum_n
 |q_{\eps,n}(\phys_\eps;b,t)-q_{\eps,n}(\Psi_\eps;b,t)|
 \le C_{b,\beta}\eps^\beta,\qquad 0<\beta<1/138 .
\end{equation}
The same bound holds for the full means. The square-root loss
also takes $2/75$ to $1/75$ for the energy state. The trial
estimate alone gives no full-interval rate for lossless Maxwell
measurements.

The same cutoff $N=N_{1/4}$ controls truncation of the actual
Maxwell readings for this pulse and conducting medium.
Retain orders $1$ through $N$ and denote the omitted absolute sum by
$B_N(V)=\sup_{0\le t\le T_*}(|q_{\eps,0}(V;b,t)|+\sum_{n>N}|q_{\eps,n}(V;b,t)|)$.
For $\Psi_\eps$, use a positive scalar majorant and two smooth
frequency windows equal to one on the incident band and its
reflection, respectively. Above $N$ each windowed field and
their joint residual cost $O(\eps^\alpha)$ in cone energy.
Equation~\eqref{eq:early-price} covers the initial layer and
spectral separation controls order zero. Applying
Eq.~\eqref{eq:mixed-power} on the omitted orders then gives
\begin{align}
 B_N(\Psi_\eps)&\le C_{b,\alpha}\eps^\alpha,
   &0<\alpha&<2/75,\label{eq:energy-prefix}\\
 B_N(\phys_\eps)&\le C_{b,\beta}\eps^\beta,
   &0<\beta&<1/138.\label{eq:physical-prefix}
\end{align}
By Eq.~\eqref{eq:field-sum}, $B_N(V)$ bounds the truncation
error in the full mean as well. The order count is
$o(\log(1/\eps))$. The cost per order and the numerical constants
remain undetermined.

\section{Relation to classical electromagnetic radiative transfer and coherent backscattering}
\label{sec:classical-comparison}

Table~\ref{tab:classical-setting} compares our pulse experiment with
two plane-wave calculations. The VRTE column refers to
Mishchenko~\cite[Eq.~(53), pp.~7122, 7132--7133]{Mishchenko2002}
and the CBS column to the layer model of Doicu and
Mishchenko~\cite{DM4}.

\newcommand{\compareentry}[1]{\raggedright #1}
\begin{table}[!htb]
\caption{Illumination, medium and observables in the three settings.}
\label{tab:classical-setting}
\centering\small\tablespacing
\setlength{\tabcolsep}{4pt}
\begin{tabular}{@{}p{.14\linewidth}p{.235\linewidth}p{.245\linewidth}p{.33\linewidth}@{}}
\toprule
& Classical VRTE & Classical CBS & Present kinetic limit \\
\midrule
Illumination &
\compareentry{Monochromatic plane wave} &
\compareentry{Obliquely incident plane wave} &
\compareentry{Finite-energy pulse specified by $(qE,H)$ at $t=0$}\tabularnewline
\addlinespace[2pt]
Geometry &
\compareentry{$N$ independent uniform positions in a convex volume} &
\compareentry{Laterally infinite plane-parallel layer} &
\compareentry{Homogeneous Poisson cloud filling $\R^3$}\tabularnewline
\addlinespace[2pt]
Particles &
\compareentry{Variable size, shape, refractive index and orientation} &
\compareentry{Identical spheres in the layer model} &
\compareentry{One body $(\chi,c,\sigma)$ with independent rotations of any common law on $\SO$}\tabularnewline
\addlinespace[2pt]
Regime &
\compareentry{Stationary transport in a sparse medium} &
\compareentry{Steady reflection from sparse and dense layers} &
\compareentry{Pulse evolution with uniform convergence on each finite interval $[0,T_*]$}\tabularnewline
\addlinespace[2pt]
Observable &
\compareentry{Local direct and diffuse Stokes radiance} &
\compareentry{Angle-dependent ladder and cross reflection matrices} &
\compareentry{Fixed phase-space test and spatially integrated cone test in $z=p+\kv/\eps$}\tabularnewline
\bottomrule
\end{tabular}
\end{table}

As $n_0\ell^3=\rho\eps\to0$, $n_0\ell^2T=\rho T/L$ stays fixed,
allowing arbitrary finite optical depth. The two laws in
Table~\ref{tab:classical-pairings} use the incoming Wigner measure
for transport and a separate calibration of the matrix power spectrum for the cone.

\begin{table}[!htb]
\caption{From single-particle scattering to polarized transport and reciprocal interference.}
\label{tab:classical-pairings}
\centering\small\tablespacing
\setlength{\tabcolsep}{4pt}
\begin{tabular}{@{}p{.15\linewidth}p{.36\linewidth}p{.45\linewidth}@{}}
\toprule
& Classical derivations & Present kinetic limit \\
\midrule
\multicolumn{3}{@{}l}{\textit{Common microscopic structure}}\\
Particle response &
\compareentry{Scattering amplitude for transport, particle $T$ matrix for layer reflection.} &
\compareentry{One finite record of the isolated particle yields the amplitude for both laws with error bounded by Eq.~\eqref{eq:record-rate}.}\tabularnewline
\addlinespace[2pt]
Averaging &
\compareentry{Paired waves scatter from the same set of particles.} &
\compareentry{Both waves see the same rotation at a shared site. Poisson order counts distinct sites even with returns.}\tabularnewline
\midrule
\multicolumn{3}{@{}l}{\textit{Vector radiative transfer}~\cite{Mishchenko2002,DM2}}\\
Propagation &
\compareentry{All other particles and the observer lie in each particle's far field. The Twersky approximation omits returns.} &
\compareentry{The field includes returns and overlapping clusters. Appendix~\ref{sec:statistics} bounds the approximation error.}\tabularnewline
\addlinespace[2pt]
Counting &
\compareentry{Ordered choices of $k$ distinct sites give $N!/(N-k)!\sim N^k$ at fixed $k$.} &
\compareentry{Poisson factorial moment measures are exact products of the intensity measure in Eq.~\eqref{eq:marked-cloud}.}\tabularnewline
\addlinespace[2pt]
Stokes transport &
\compareentry{Extinction uses the mean forward amplitude. Equal visit orders give the ladder gain.} &
\compareentry{Only the ladder survives in diffuse transport. The gain averages $\Scat_g\StJ\Scat_g^*$ [Eq.~\eqref{eq:stokes-matrices}].}\tabularnewline
\midrule
\multicolumn{3}{@{}l}{\textit{Coherent backscattering}~\cite{Mishchenko1992,DM4}}\\
Path reversal &
\compareentry{Maximally crossed diagrams pair opposite visit orders.} &
\compareentry{The cone admits the ladder and reversal for $n\ge2$. Equation~\eqref{eq:selection-power} controls the rest up to a growing cutoff.}\tabularnewline
\addlinespace[2pt]
Reciprocity &
\compareentry{Reciprocity converts cyclical diagrams into ladder diagrams with reversed directions.} &
\compareentry{In the ordered two-frequency recursion, reversal adds a transpose and a shift $-(p_0+p_n)$ [Eqs.~\eqref{eq:reverse-chain} and \eqref{eq:reverse-dyad}].}\tabularnewline
\addlinespace[2pt]
Cone profile &
\compareentry{The endpoint separation couples to the sum of incident and outgoing wave vectors.} &
\compareentry{Reversal samples $\Gamma_\varphi(d_\pi+(u-v)\om)$. The longitudinal offset probes the entrance-time difference [Eq.~\eqref{eq:path-profile}].}\tabularnewline
\addlinespace[2pt]
Exact opposition &
\compareentry{The cross matrix is related to the multiple-scattering part of the ladder matrix.} &
\compareentry{In the wide-beam limit both weights agree for $n\ge2$ in the reciprocal channel. The enhancement is $2-D_1^\circ/D^\circ$ for $D^\circ>0$ [Eq.~\eqref{reciprocal-enhancement}].}\tabularnewline
\bottomrule
\end{tabular}
\end{table}

A plane wave has infinite energy in $\R^3$. For $\varphi(x/W)$ with
$\varphi(0)=1$, Eq.~\eqref{plane-wave} takes $\eps\downarrow0$ before
$W\to\infty$ at fixed $T$. Only the integrated cone mean is divided
by $W^3\|\varphi\|_2^2$. The overlap tends to one while the entrance
times $u,v$ remain in $[0,T-|\pi|]$. Steady layer reflection also
requires sustained illumination and boundary data.

\clearpage
\twocolumngrid
\referencefile
\end{document}